\documentclass[amsmath,amssymb,twocolumn,amsfonts,superscriptaddress]{revtex4-2}
\usepackage{graphicx}
\usepackage{epsfig}
\usepackage{bm}
\usepackage{bbm,mathbbol}
\usepackage{braket,bigints}
\usepackage[T1]{fontenc}
\usepackage[utf8]{inputenc}
\usepackage{lmodern}
\usepackage{geometry}
\usepackage{amsmath,amssymb,amsthm,mathtools,bm}
\usepackage{physics}
\usepackage{siunitx}
\usepackage{enumitem}
\usepackage{hyperref}
\usepackage{stmaryrd,mathtools}
\usepackage{csquotes}
\usepackage{placeins}
\usepackage[normalem]{ulem}

\hypersetup{colorlinks=true,linkcolor=blue,citecolor=blue,urlcolor=blue}

\def\UoC{\small{Department of Physics, University of Crete, 70013 Heraklion, Greece}}
\def\UNSW{\small{School of Physics, University of New South Wales, Sydney 2052, Australia}}
\def\HIM{\small{Helmholtz Institute Mainz, 55099 Mainz, Germany}}
\def\GSI{\small{GSI Helmholtzzentrum f\"ur Schwerionenforschung GmbH, 64291 Darmstadt, Germany}}
\def\JGU{\small{Johannes Gutenberg University, Mainz 55128, Germany}}
\def\UCB{\small{Department of Physics, University of California at Berkeley, Berkeley, California 94720-7300, USA}}
\def\PTB{\small{Department of Biosignals, Physikalisch-Technische Bundesanstalt, 10587 Berlin, Germany}}

\usepackage{tikz,xcolor,hyperref}
\definecolor{lime}{HTML}{A6CE39}
\DeclareRobustCommand{\orcidicon}{%
	\begin{tikzpicture}
	\draw[lime, fill=lime] (0,0) 
	circle [radius=0.16] 
	node[white] {{\fontfamily{qag}\selectfont \tiny ID}};	\draw[white, fill=white] (-0.0625,0.095) 
	circle [radius=0.007];	\end{tikzpicture}
	\hspace{-2mm}}
\foreach \x in {A,...,Z}{%
	\expandafter\xdef\csname orcid\x\endcsname{\noexpand\href{https://orcid.org/\csname orcidauthor\x\endcsname}{\noexpand\orcidicon}}
}

\begin{document}

\title{A search for oscillating parity non-conservation}

\author{D. Antypas\orcidD{}}\email{dantypas@physics.uoc.gr}
\affiliation{\UoC}

\author{A.M. Fabricant\orcidC}
\affiliation{\PTB}

\author{V.V. Flambaum\orcidA{}}\email{v.flambaum@unsw.edu.au}
\affiliation{\UNSW}

\author{D. Budker\orcidB{}}
\affiliation{\HIM}
\affiliation{\GSI}
\affiliation{\JGU}
\affiliation{\UCB}

\begin{abstract}

We report on a search for temporal oscillations of atomic parity non-conservation
(PNC) using previous measurements in four spin-zero ytterbium isotopes. Such
oscillations may arise if a cosmic field modulates the electron--nucleon weak
interaction, or if atomic electrons interact with pseudoscalar or pseudovector
cosmic fields. No statistically significant signal is observed for frequencies
from $5.62\times10^{-7}$ to $2.5\times10^{-4}$\,Hz. We exclude, at the 95\%
confidence level, fractional oscillations of the neutral-current interaction
strength with amplitudes above 2.3\% at low frequencies and 3.3\% at the upper
end of the range. We derive corresponding limits on oscillating proton and
neutron weak couplings, and discuss interpretations in terms of a scalar field
interacting with the $Z$ boson or with new light mediators. The data also
constrain oscillating and static pseudovector couplings of the electron. A search for sidereal variations of the PNC amplitude yields no conclusive evidence for such an effect.

\end{abstract}

\date{\today}

\maketitle

\section{Introduction}

Atomic parity non-conservation (PNC) serves as a probe of
the electroweak interaction at low energies, complementing
high-energy experiments. Experimental determinations
of atomic PNC effects, combined with atomic structure
calculations, have enabled precision tests of the Standard
Model (SM) and searches for interactions beyond the SM\,\cite{GingesPR2004,SafronovaRMP2018,RobertsARNPS2015,
gwiQST22,GingesEPP2026}.

Measurements along isotopic chains offer an additional
approach to atomic PNC\,\cite{DzubaZPD1986}, because the
variation of the PNC amplitude with neutron number can
be investigated without relying on atomic structure
calculations, whose attainable accuracy may hinder
interpretation of experiments. Such isotopic variation
has been observed in ytterbium (Yb), confirming the
predicted dependence on the nuclear weak charge\,\cite{AntypasNP2019,AntypasPRA2019}, and related
experiments are underway\,\cite{NanosADP2025}.

A time-dependent PNC amplitude may arise from a
modulation of the electron--nucleon weak interaction.
For example, a cosmic field may modulate the mass of
the $Z$ boson or the masses and couplings of new
mediators of the interaction. In the latter case,
an oscillating PNC contribution need not be accompanied
by a static one.
Static interactions of this type, mediated by new bosons, belong to the exotic
spin-dependent interactions reviewed in Ref.\,\cite{CongRMP2025}; here we search
for their time-dependent counterparts.

Alternatively, interactions of atomic electrons with
hypothetical parity-odd cosmic fields may give rise
to static or time-dependent PNC amplitudes\,\cite{RobertsPRL2014,RobertsPRD2014}.
Pseudoscalar (PS) cosmic fields are considered, for
instance, in models of dark matter, including the
QCD axion\,\cite{PecceiPRL1977,PecceiPRD1977} and
axionlike particles (ALPs)\,\cite{ChoiARNPS2021,MarshPR2016}.
Pseudovector (PV) fields are motivated in extensions
of the SM involving Lorentz-symmetry violation\,\cite{ColladayPRD1997}. Parity-odd cosmic fields have
also been considered in chiral molecules, where
cosmic PNC observables may appear in spectroscopic
comparison of molecular enantiomers\,\cite{GaulPRL2020}.

Here we revisit time-stamped PNC measurements in four
spin-zero Yb isotopes, detailed in
Refs.\,\cite{AntypasNP2019,AntypasPRA2019}, and search
for oscillations of the PNC amplitude over a broad
frequency range. To our knowledge, this is the first
broadband search for oscillations of atomic parity
violation. 
At high energies, a recent study searched for modulations
of the left--right asymmetry in $Z$-boson production
at the sidereal, solar-day and annual frequencies
using SLD data\,\cite{ChungArXiv2026}.

The measurements of different isotopes allow us to
search separately for oscillations of the overall
neutral-current interaction strength and of the
proton and neutron weak couplings. We interpret
the resulting limits in terms of interactions of
a scalar field with the $Z$ boson and of models
involving new mediators, including field-induced
mixing between two mediators. We also constrain
oscillating and static PV electron interactions and
oscillating PS electron interactions, and search
for possible sidereal variations of the PNC amplitude
arising from the Earth's rotation relative to
cosmic background fields.

\section{Theory}
\label{sec:theory}
\newcommand{\DraftNote}[1]{\par\noindent\textcolor{magenta}{\textbf{[Draft:} #1\textbf{]}}\par}
\newcommand{\TBD}{\textcolor{magenta}{TBD}}

\subsection{Standard-Model PNC and isotope dependence}

Atomic PNC arises mainly from the
weak interaction between atomic electrons and the nucleus\,\cite{SafronovaRMP2018,RobertsARNPS2015}. For the dominant,
nuclear-spin-independent contribution, the effective interaction within the Standard Model (SM) can
be written as
\begin{equation}
 H_{\mathrm{SM}}^{\mathrm{PNC}}=\frac{G_F}{2\sqrt{2}}\,
 Q_W\,\rho(\bm r)\,\gamma^5\,,
 \label{eq:theory_SM}
\end{equation}
where $G_F$ is the Fermi constant for the weak interaction, $\gamma^5$ is the fifth Dirac matrix,
and $\rho$ is the nuclear weak-charge distribution.
The nuclear weak charge is\,\cite{PDG2024}
\begin{equation}
 Q_W(N)\simeq -0.989\,N+0.071\,Z\,,
 \label{eq:theory_QW}
\end{equation}
where $Z$ and $N$ are the proton and neutron numbers, respectively.
The weak interaction mixes atomic states of opposite parity,
inducing a PNC electric-dipole (E1) transition
amplitude between states of the same nominal parity.
This amplitude, denoted in the present work by $\zeta$,
is related to the weak charge:
\begin{equation}
 \zeta_{\mathrm{}}=k_{\mathrm{}}Q_W\,,
 \label{eq:theory_zeta_SM}
\end{equation}
where $k_{\mathrm{}}$ is a constant. Considering an isotopic chain of an element, $k$ is roughly independent of the neutron number. However, variations in the spatial distributions of neutrons and protons  between isotopes introduce a moderate nuclear dependence. It follows from\,\cite{DereviankoPRA2002, BrownPRC2009,ViatkinaPRC2019} (see Appendix\,\ref{app:nuclear_corrections}) that the amplitude $\zeta$ can be factorized as:
\begin{equation}
\zeta_{\mathrm{}}(N)
\simeq k_{\mathrm{at}} Q_W(N)
\left[\frac{R_p(N)}{R_{p,\mathrm{ref}}}\right]^{2\gamma-2}
[1+\delta_{\mathrm{NS}}(N)]\,.
\label{eq:zeta_nuclear}
\end{equation}

\noindent Here, $k_{\mathrm{at}}$ is an isotope-independent
atomic coefficient, $R_p(N)$ is the nuclear rms
charge radius, $R_{p,\mathrm{ref}}$ is the radius of a reference
isotope, and $\gamma=\sqrt{1-(\alpha Z)^2}$.
The neutron-skin correction is given by\,\cite{DereviankoPRA2001, BrownPRC2009} 
%
\begin{equation}
\delta_{\mathrm{NS}}(N)
\simeq -\frac{3}{7}(\alpha Z)^2
\frac{\Delta R_{np}(N)}{R_p(N)}\,,
\label{eq:neutron_skin_correction}
\end{equation} 

\noindent where $\Delta R_{np}=R_n-R_p$ is the neutron-skin
thickness. For Yb, this correction is of
order $10^{-3}$\,\cite{BrownPRC2009}. Equation\,(\ref{eq:zeta_nuclear}) can be written as
\begin{equation}
\zeta_{\mathrm{}}(N)
\simeq k_{\mathrm{at}} F(N)\,,
\label{eq:zeta_compact}
\end{equation}
 with
\begin{equation}
F(N)=
 Q_W(N)
\left[\frac{R_p(N)}{R_{p,\mathrm{ref}}}\right]^{2\gamma-2}
[1+\delta_{\mathrm{NS}}(N)]\,.
\label{eq:F_N_def}
\end{equation}

\noindent Neglecting the neutron skin and the variation of charge radius, that is, taking $\Delta R_{np}(N)\rightarrow 0$ and $R_p(N)\rightarrow R_{\text{ref}}$, one obtains $F(N)\rightarrow Q_W(N)$, and the Eq.\,(\ref{eq:zeta_compact}) reduces to Eq.\,(\ref{eq:theory_zeta_SM}). Equation\,(\ref{eq:zeta_compact}) describes the isotope dependence
of the static SM contribution to the PNC amplitude and is used
for this contribution in all fits to the measured data. 

%
%
The four Yb isotopes considered here have zero nuclear spin, so
the present analysis is restricted to nuclear-spin-independent PNC.
Measurements in isotopes with nonzero nuclear spin would also
allow a search for oscillating nuclear-spin-dependent PNC,
including anapole-moment contributions\,\cite{RobertsPRD2014}.

\subsection{Oscillating electron--nucleon weak interactions}
\label{sec:weak_modulation_theory}

A time-dependent PNC amplitude may arise from a modulation of the electron--nucleon weak interaction. For example,
the strength of the interaction may vary
in time due to an interaction of a field with the mediator or with
  the electron--Z-boson  vertex (see below).
We distinguish a variation in the
overall strength of the neutral-current interaction from a
variation in its proton or neutron contribution. The electron-axial,
nucleon-vector interaction is described by the effective
Lagrangian\,\cite{PDG2024}
\begin{equation}
\mathcal{L}_{AV}=\frac{G_F}{\sqrt{2}}
\sum_{j=p,n} C_{1j}
(\bar e\gamma^\mu\gamma^5 e)(\bar j\gamma_\mu j)\,.
\label{eq:L_AV}
\end{equation}

\noindent Here, $e$ and $j=p,n$ denote the electron and nucleon
Dirac fields, respectively, and $\gamma^\mu$, $\gamma_\mu$,
 $\gamma^5$ are Dirac matrices. The corresponding nuclear weak charge is
\begin{equation}
Q_W=-2[Z C_{1p}+N C_{1n}]\,,
\label{eq:QW_C1}
\end{equation}
where $C_{1p}$ and $C_{1n}$ are dimensionless coefficients of the
electron-axial, nucleon-vector interaction, with
$C_{1p}^{\rm SM}\simeq-0.0355$ and
$C_{1n}^{\rm SM}\simeq0.4945$ for Eq.\,(\ref{eq:theory_QW}).
At fixed $G_F$, an oscillation of one or both coefficients gives
\begin{equation}
\delta Q_W(N,t)=-2[Z\delta C_{1p}(t)+N\delta C_{1n}(t)]\,.
\label{eq:delta_QW_C1}
\end{equation}
For contact interactions (whose range is much smaller
than the nuclear radius), the isotope dependences of the
oscillatory PNC contributions associated with
Eq.\,(\ref{eq:delta_QW_C1}) are proportional to
$(R_p/R_{p,\mathrm{ref}})^{2\gamma-2} Zq_p(N)$ and
$(R_p/R_{p,\mathrm{ref}})^{2\gamma-2} Nq_n(N)$, where $q_p$ and
$q_n$ are nuclear overlap factors accounting for the spatial
overlap of the electron wavefunction with the proton and
neutron distributions, respectively
(see Appendix\,\ref{app:nuclear_corrections}).
Neglecting the small isotopic variations of these nuclear
factors, the oscillatory PNC contribution is
proportional to $Z$ for a proton-only interaction or $N$
for a neutron-only interaction. Nuclear corrections to
the static SM amplitude are retained in all analysis cases.

A variation in the overall neutral-current strength, by contrast,
can be parametrized as
\begin{equation}
G_{\rm NC}^{\rm eff}(t)=G_F[1+\epsilon_G(t)]\,,
\label{eq:GNC_effective}
\end{equation}
keeping the relative proton and neutron weak couplings and the
nuclear distributions fixed. In this case $Q_W$ is constant and,
to first order,
\begin{equation}
\delta\zeta_G(N,t)=k_{\mathrm{at}}F(N)\epsilon_G(t)\,.
\label{eq:zeta_G}
\end{equation}
Here $G_{\rm NC}^{\rm eff}$ denotes the effective strength of the
neutral-current interaction probed by atomic PNC. A modulation
of the $Z$ boson mass, with the electroweak couplings kept fixed, is
one possible origin of $\epsilon_G(t)$ (Sec.\,\ref{sec:Z_mass}).
In our analysis (Sec.\,\ref{app:data}), we search separately for
sinusoidal modulations of the proton weak coupling, the neutron
weak coupling and the overall neutral-current interaction strength.
The corresponding oscillating PNC contributions are independent
of $N$, proportional to $N$, and proportional to $F(N)$,
respectively, in the approximations described above. The results
are used to constrain the respective modulation amplitudes in
Secs.\,\ref{sec:GNC_result} and \ref{sec:C1_results}.

\subsection{Electronic interactions with parity-odd fields}
\label{sec:electron_theory}

Roberts \emph{et al.}\,\cite{RobertsPRL2014,RobertsPRD2014}
showed that parity-odd cosmic fields can induce atomic PNC and used previous measurements to constrain such interactions. They considered
the following interactions of atomic electrons with pseudoscalar (PS) and
pseudovector (PV) fields,
described by the Hamiltonians
\begin{align}
 \hat h^{\mathrm{PV}}_{\gamma^5}(t)
  &=b_0(t)\gamma^5\,,
  \label{eq:theory_b0}\\
 \hat h^{\mathrm{PS}}_{\gamma^5}(t)
  &=\eta\hbar\omega_\phi\sin(\omega_\phi t)\gamma^5\,,
  \label{eq:theory_PS_h_eta}\\
 \hat h^{\mathrm{PS}}_{i\gamma^0\gamma^5}(t)
  &=i\zeta_{\mathrm{PS}}m_ec^2\cos(\omega_\phi t)
    \gamma^0\gamma^5\,,
  \label{eq:theory_PS_h_zeta}
\end{align}

\noindent where $m_e$ is the electron mass, $c$ is the speed
of light, and $\hbar$ is the reduced Planck constant. The first, PV interaction involves the temporal component of a
PV field, which may be static, $b_0(t)=b_0$,
or oscillating, $b_0(t)=b_0\sin(\omega_b t)$, where
$\omega_b$ is the angular frequency of the PV field.
The two PS Hamiltonians correspond, respectively, to derivative
and direct (pseudoscalar) forms of the coupling to a PS field
$\phi(t)=\cos(\omega_\phi t)$ of angular frequency $\omega_\phi$,
with its amplitude absorbed into the coupling constants
$\eta$ and $\zeta_{\mathrm{PS}}$. These PS interactions yield
a time-dependent PNC observable only. A static PS field does
not induce, to first order, an atomic PNC amplitude\,\cite{RobertsPRL2014,RobertsPRD2014}.

If the exotic-field oscillation energy is much smaller than the
relevant opposite-parity level splittings (as is the case for all atomic PNC studies to date), the interactions of Eq.\,(\ref{eq:theory_b0},\ref{eq:theory_PS_h_eta},\ref{eq:theory_PS_h_zeta}) induce the following shifts to the PNC amplitudes\,\cite{RobertsPRL2014,RobertsPRD2014}:
\begin{align}
\delta\zeta_{\mathrm{PV}}(t)
  &=K_{\mathrm{PNC}}^{\mathrm{}}\,b_0(t)\,,
  \label{eq:theory_conversion}\\
 \delta\zeta_{\mathrm{PS},\eta}(t)
  &=K_{\mathrm{PNC}}^{\mathrm{}}\,\eta\hbar\omega_\phi
       \sin(\omega_\phi t)\,,
  \label{eq:theory_PS_eta}\\
 \delta\zeta_{\mathrm{PS},\zeta}(t)
  &=K_{\mathrm{PNC}}^{\mathrm{}}\,
       \frac{\zeta_{\mathrm{PS}}\hbar\omega_\phi}{2}
       \sin(\omega_\phi t)\,.
  \label{eq:theory_PS_zeta}
\end{align}
The  atomic-structure coefficient $K_{\mathrm{PNC}}$ in these expressions has been calculated for several atomic transitions\,\cite{RobertsPRL2014, RobertsPRD2014}.
The two PS interactions yield the same PNC amplitude
for $\eta=\zeta_{\mathrm{PS}}/2$. 
The corresponding interpretation in terms of an ALP coupling
is given in Sec.\,\ref{sec:ALP}.

Neglecting small isotope-dependent variations in $K_{\mathrm{PNC}}$,
the PV and PS electron interactions induce a common oscillating
contribution to $\zeta$ across all isotopes. In the present
search, these interactions are therefore described by the
same isotope-independent oscillating term as the proton-only
weak interaction of Sec.\,\ref{sec:weak_modulation_theory}.
The corresponding sensitivity to oscillations of $\zeta$
is used to constrain the oscillating PV electron coupling
and the PS electron interaction in Sec.\,\ref{sec:electron_result}.



Atomic PNC measurements were analyzed in\,\cite{RobertsPRL2014,RobertsPRD2014} to constrain the static
electron coupling $b_0^e$, yielding limits of
$|b_0^e|<7\times10^{-15}$\,GeV for Dy and
$|b_0^e|<2\times10^{-12}$\,GeV for Yb.
In the present work, we use the isotope dependence of the
measured PNC amplitudes to improve the Yb-specific constraint
on $b_0^e$ (Sec.\,\ref{sec:static_PV}).

\subsection{Sidereal variations}
Sidereal variations of an atomic PNC amplitude may arise from anisotropic PNC interactions with cosmic background fields.
For example, the spatial tensor interaction discussed in\,\cite{RobertsPRD2014}
can produce PNC amplitudes that depend on the
orientation of the laboratory relative to the cosmic
background. The Earth's rotation may then lead to
modulation at the sidereal frequency and its second
harmonic. 
A further, velocity-suppressed sidereal contribution can arise
from the Lorentz transformation of a cosmic PV field into the
moving atom's rest frame.

Motivated by these possibilities, we search for isotope-independent
PNC modulations at the sidereal frequency and its second
harmonic (Sec.\,\ref{sec:sidereal}). We limit this analysis
to the PNC observable, since a conversion into constraints on
the underlying tensor interaction would require relativistic
calculations of the orientation-dependent atomic response.

\begin{figure*}[t]
    \centering    \includegraphics[width=1.0\textwidth]{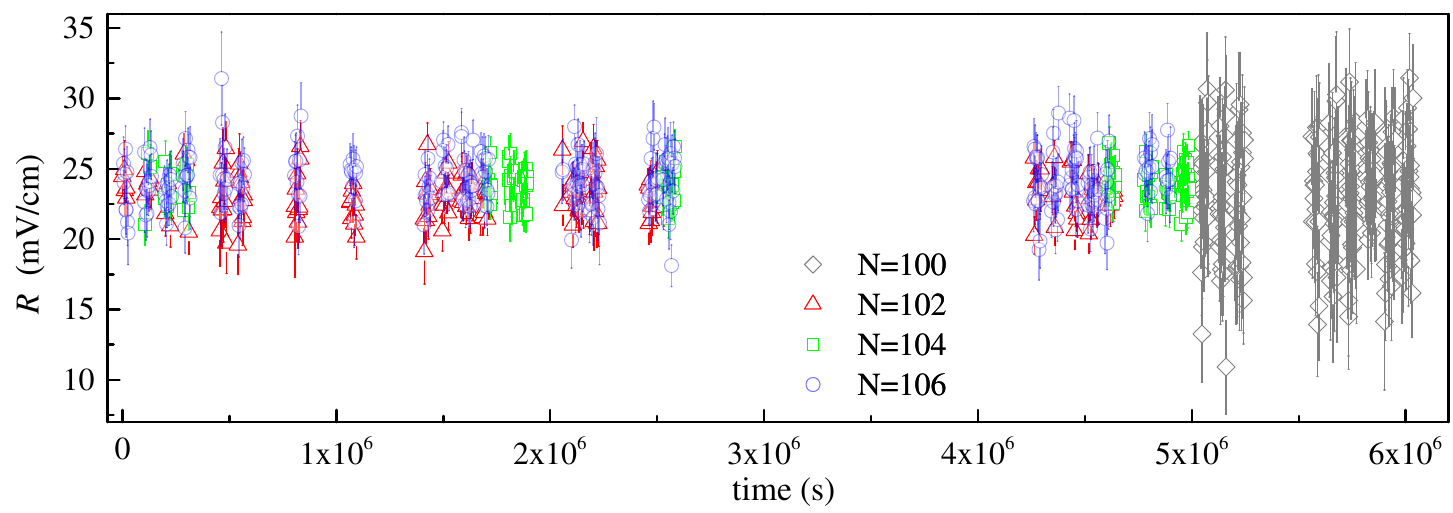}
 \caption{ 
  \small{Measured PNC amplitude ratios $R=-\zeta/\beta$ for the four spin-zero Yb isotopes. The dataset consists of 861 measurements: 251 for $N=100$, 193 for $N=102$, 127 for $N=104$, and 290 for $N=106$. These data were taken between November 2017 and January 2018\,\cite{AntypasNP2019, AntypasPRA2019}. Vertical bars represent the respective experimental uncertainties.}
}
    \label{fig:RawData}
\end{figure*}

\begin{figure}[ht!]
  \centering    \includegraphics[width=\columnwidth]{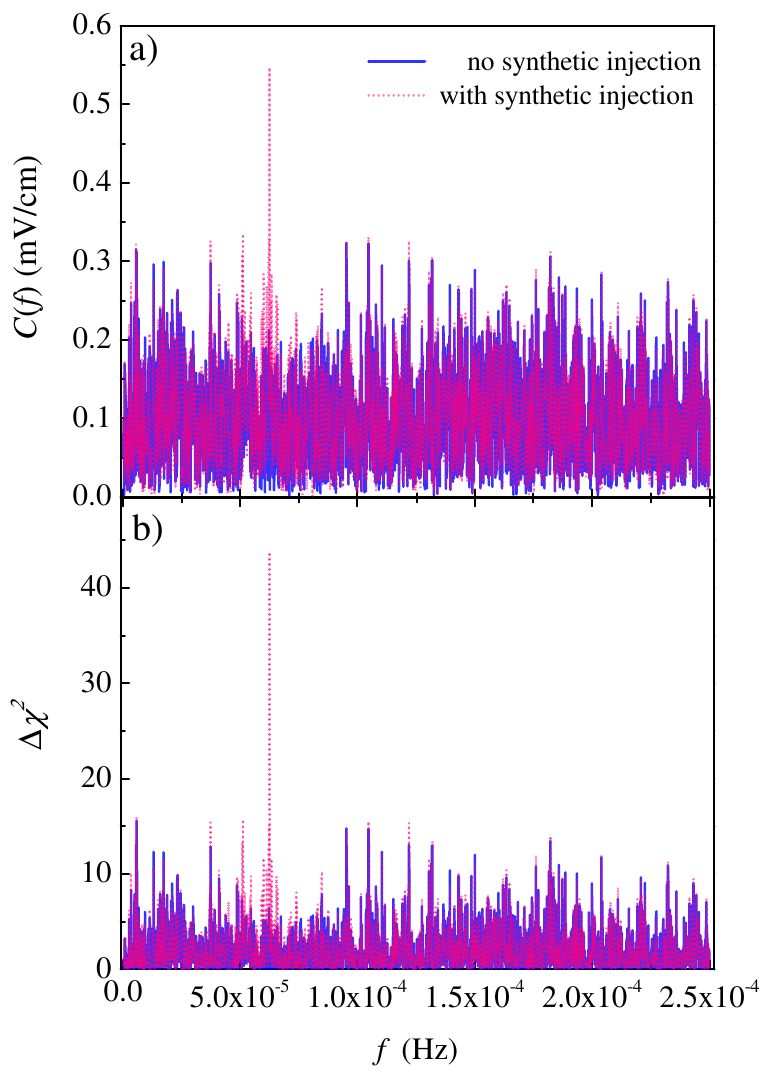}
 \caption{ 
  \small{(a) Spectrum $C_1(f)$ for the measured $R$ values (blue), using the isotope-independent template $T_1=1$, compared with the result obtained after adding a test sinusoidal signal of amplitude $0.5$\,mV/cm, frequency $6.25\times10^{-5}$\,Hz, and randomly chosen phase of $3.96$\,rad (magenta). (b) Corresponding spectrum of $\Delta\chi^2(f)$. The largest periodogram peak in the experimental data occurs near $f=5.8\times10^{-6}$\,Hz, with $C\simeq0.31$\,mV/cm and $\Delta\chi^2_{\max,\mathrm{obs}}=15.56$.} }

    \label{fig:C(f)}
\end{figure}

\section{Data analysis and  methodology}
\label{app:analysis}

\subsection{Experimental data and frequency-domain analysis}
\label{app:data}

The Yb PNC experiment\,\cite{AntypasNP2019,AntypasPRA2019,AntypasHFI2017} determined the ratio
$R\equiv-\zeta/\beta$ in a chain of isotopes, where  $\beta=2.24(12)\times10^{-8}\,
ea_0/(\mathrm{V/cm})$ is the vector transition polarizability of the
$6s^2\,{}^1S_0\!\rightarrow\!5d6s\,{}^3D_1$
transition\,\cite{BowersPRA1999,StalnakerPRA2006}, an isotope-independent parameter.

The present analysis was carried out using 861 measurements of $R$
in the four spin-zero
ytterbium isotopes,
$^{170}$Yb, $^{172}$Yb, $^{174}$Yb, and $^{176}$Yb (Fig.\,\ref{fig:RawData}).
Each measurement point corresponds to an acquisition time of
$\approx$\,30\,min. The complete dataset spans 
70 days, with irregular sampling resulting from interruptions
in data taking and changes between the measured isotopes.

A measurement $i$ is characterized by its measured ratio
$R_i$, timestamp $t_i$, neutron number $N_i$, and experimental
uncertainty $\sigma_i$. The corresponding neutron numbers are
$N=100,102,104,$ or $106$. The individual experimental
uncertainties were used as weights in the analysis, with
$w_i=1/\sigma_i^2$.

To search for a possible oscillatory contribution to $R$,
we constructed  a periodogram\,\cite{BaluevMNRAS2008}, by fitting to models with and without a temporal
component, and comparing the  residual $\chi^2$ values of the fits.

The \textit{null} model has no time dependence:
\begin{equation}
R^{null}_i =
a+b\,F(N_i)\,,
\label{eq:signal_model_null}
\end{equation}

\noindent with the parameters $a,\,b$ to be determined from fitting the experimental data. The term $b\,F(N_i)$ describes the SM contribution in the approximation of Eq.\,(\ref{eq:zeta_compact}). The offset $a$ allows for a static, isotope-independent contribution beyond the SM (or a residual experimental offset), and is retained in all fits. Table\,\ref{tab:nuclear_parameters} lists the values for $F(N)$ computed for the four Yb isotopes measured\,\cite{AntypasNP2019, AntypasPRA2019}, using the Yb nuclear data in Ref.\,\cite{BrownPRC2009}.

\begin{table}[t]
\caption{Nuclear parameters for the four Yb isotopes
from Ref.\,\cite{BrownPRC2009} and the corresponding
values of the function $F(N)$.
The latter are calculated using  $R_{p,\mathrm{ref}}=5.173$\,fm.}
\label{tab:nuclear_parameters}
\begin{ruledtabular}
\begin{tabular}{lcccc}
 & $^{170}$Yb & $^{172}$Yb & $^{174}$Yb & $^{176}$Yb \\
\hline
$N$ & 100 & 102 & 104 & 106 \\
$R_p$ (fm) & 5.163 & 5.171 & 5.173 & 5.193 \\
$\delta_{\mathrm{NS}}\times10^4$
 & $-33(8)$ & $-38(9)$
 & $-44(11)$ & $-46(14)$ \\
$F(N)$
 & $-93.67$ & $-95.55$
 & $-97.46$ & $-99.30$ \\
\end{tabular}
\end{ruledtabular}
\end{table}

The \textit{full} model contains additionally an oscillating component
whose dependence on neutron number is chosen according to the
interaction being tested:
\begin{equation}
\begin{split}
R^{{full}}_{i,X}={}&a+bF(N_i)\\
 &+T_X(N_i)\left[A_X(f)\cos(2\pi f t_i)\right.\\
 &\hspace{23mm}\left.+B_X(f)\sin(2\pi f t_i)\right]\,.
\end{split}
\label{eq:signal_model_full}
\end{equation}
The three choices for $T_X(N)$, following the isotope
dependences discussed in Secs.\,\ref{sec:weak_modulation_theory}
and \ref{sec:electron_theory}, are listed in
Table\,\ref{tab:templates}. The neutron and neutral-current
factors are normalized to unity at $N_\star=104$ ($^{174}$Yb).
With this choice, the oscillation amplitude
$C_X=\sqrt{A_X^2+B_X^2}$ corresponds to that of
$^{174}$Yb in all three models, allowing a direct
comparison of the fitted amplitudes.

\begin{table}[t]
\caption{Oscillation templates used in independent fits of the
Yb isotope data. All are normalized at $N_\star=104$. 
}
\label{tab:templates}
\begin{ruledtabular}
\begin{tabular}{cll}
$X$ & $T_X(N)$ & Interpretation \\
\hline
$1$ & $1$ & Additive / proton only \\
$n$ & $N/104$ & Neutron only \\
$G$ & $F(N)/F(104)$ & Overall neutral current \\
\end{tabular}
\end{ruledtabular}
\end{table}

We fit a weighted sum of squares to the \textit{null} model by minimizing
\begin{equation}
\chi_{null}^2=
\sum_{i=1}^{861}
\frac{
\left[R_i-R^{null}_{\mathrm{model}}(N_i)\right]^2
}{
(\sigma_i^{exp})^2
}\,.
\label{eq:chi2_fit_null}
\end{equation}

\noindent In addition, within a range of  frequencies $f$ determined by experimental conditions (see below), we fit the experimental data to the \textit{full} model, minimizing  
\begin{equation}
\chi^2_{full,X}(f)=
\sum_{i=1}^{861}
\frac{
\left[R_i-R^{{full}}_{i,X}(t_i,N_i;f)\right]^2
}{
(\sigma_i^{exp})^2
}\,.
\label{eq:chi2_fit_full}
\end{equation}
\noindent The fit parameters of the \textit{full} model are determined simultaneously at
every trial frequency $f$ for each template independently. In particular, the parameters
$a$ and $b$ are allowed to readjust with frequency. 
The fitted oscillation amplitude is calculated as
\begin{equation}
C_X(f)=\sqrt{A_X(f)^2+B_X(f)^2}\,.
\label{eq:Cf}
\end{equation}

The frequency range for fitting is chosen according to the total
experimental duration $T=6,035,040$\,s (70 days) 
and the $\approx$\,30\,min
measurement duration per data point. We use a minimum frequency  
$f_{\min}=1/T\approx1.66\cdot10^{-7}$\,Hz, a maximum frequency that is 90\% of the nominal Nyquist frequency, 
$f_{\max}=0.9/(2\times1800\,\mathrm{s})=2.5\cdot10^{-4}$\,Hz. The frequency
step was $\delta f=1/(5T)\approx3.3\cdot 10^{-8}$\,Hz.

We show the resulting spectrum for the isotope-independent template, $C_1(f)$, in Fig.\,\ref{fig:C(f)}a. In the same plot, we superimpose for comparison the spectrum obtained by injecting into the experimental data a synthetic signal of a \mbox{0.5\,mV/cm} amplitude.
\subsection{Periodogram construction and candidate identification}
\label{app:periodogram}
The statistical significance of a possible oscillatory
signal was evaluated by comparing the residual $\chi^2$ of the \textit{null} and \textit{full} models [Eq.\,(\ref{eq:chi2_fit_null}-\ref{eq:chi2_fit_full})]. Specifically, at each trial frequency, we considered the improvement obtained by
including the oscillatory component. This was quantified by
\begin{equation}
\Delta\chi_X^2(f)
=
\chi^2_{null}
-
\chi^2_{full,X}(f)\,,
\label{eq:delta_chi2}
\end{equation}
\noindent which is plotted for $X=1$ in Fig.\,\ref{fig:C(f)}b. 

The strongest oscillation candidate observed in the periodogram was identified through 
\begin{equation}
\Delta\chi^2_{\max,\mathrm{obs},X}
=
\max_f\Delta\chi^2_{\mathrm{obs},X}(f)\,.
\label{eq:delta_chi2_max}
\end{equation}

\noindent For the isotope-independent template ($X=1$) we obtained 
$
\Delta\chi^2_{\max,\mathrm{obs},1}=15.56$ (Fig.\,\ref{fig:C(f)}b). In order to evaluate the
global significance of the maximum within the scanned frequency range for each template, we use Monte Carlo (MC) simulations.
\subsection{Noise-only Monte Carlo simulations and global significance}
\label{app:null_MC}

To determine the distributions of periodogram maxima expected
in the absence of an oscillatory signal, we generated ensembles of
synthetic, noise-only datasets (3000 realizations for each fit template).
Each dataset contained 861 measurements,
retaining the original timestamps and isotope sequence of the experimental data set.
The simulated values of $R$ were generated according to
\begin{equation}
R_i^{\mathrm{MC}}
=
a_{\mathrm{null}}
+
b_{\mathrm{null}}F(N_i)
+
\eta_i\,,
\label{eq:MC_null}
\end{equation}
using the values $a_{\mathrm{null}}= 0.1\pm3.2$ and $b_{\mathrm{null}}= -0.243\pm0.033$\,mV/cm obtained from \textit{null}-model fit to the
experimental data. The quoted fit uncertainties are those of the joint fit of the two parameters. The random fluctuations $\eta_i$ were drawn independently
from zero-mean Gaussian distributions, with isotope-specific standard
deviations
$\sigma_{\mathrm{iso}}$. These $\sigma_{\mathrm{iso}}$ were obtained from the statistical properties of the measured ratios\,\cite{AntypasPRA2019}. Specifically, we used 
$\sigma_{\mathrm{iso}} = 3.66,\ 1.41,\ 1.30,\ \text{and}\ 1.72$\,mV/cm
for the isotopes $^{170}$Yb, $^{172}$Yb, $^{174}$Yb,
and $^{176}$Yb, respectively.


Each simulated ratio $R_i^{\mathrm{MC}}$ of Eq.\,(\ref{eq:MC_null})  was assigned the experimental error bar
of the respective measured data point. Therefore, the
weighted fits employed the original, timestamp-associated
experimental errors and respective weights
\begin{equation}
w_i^{\mathrm{MC}}
=
\frac{1}{(\sigma_i^{\mathrm{exp}})^2}\,.
\label{eq:MC_weights_primary}
\end{equation}

\noindent This choice takes into account varying experimental conditions during data acquisition.



%

\begin{figure}[ht!]
    \centering    \includegraphics[width=\columnwidth]{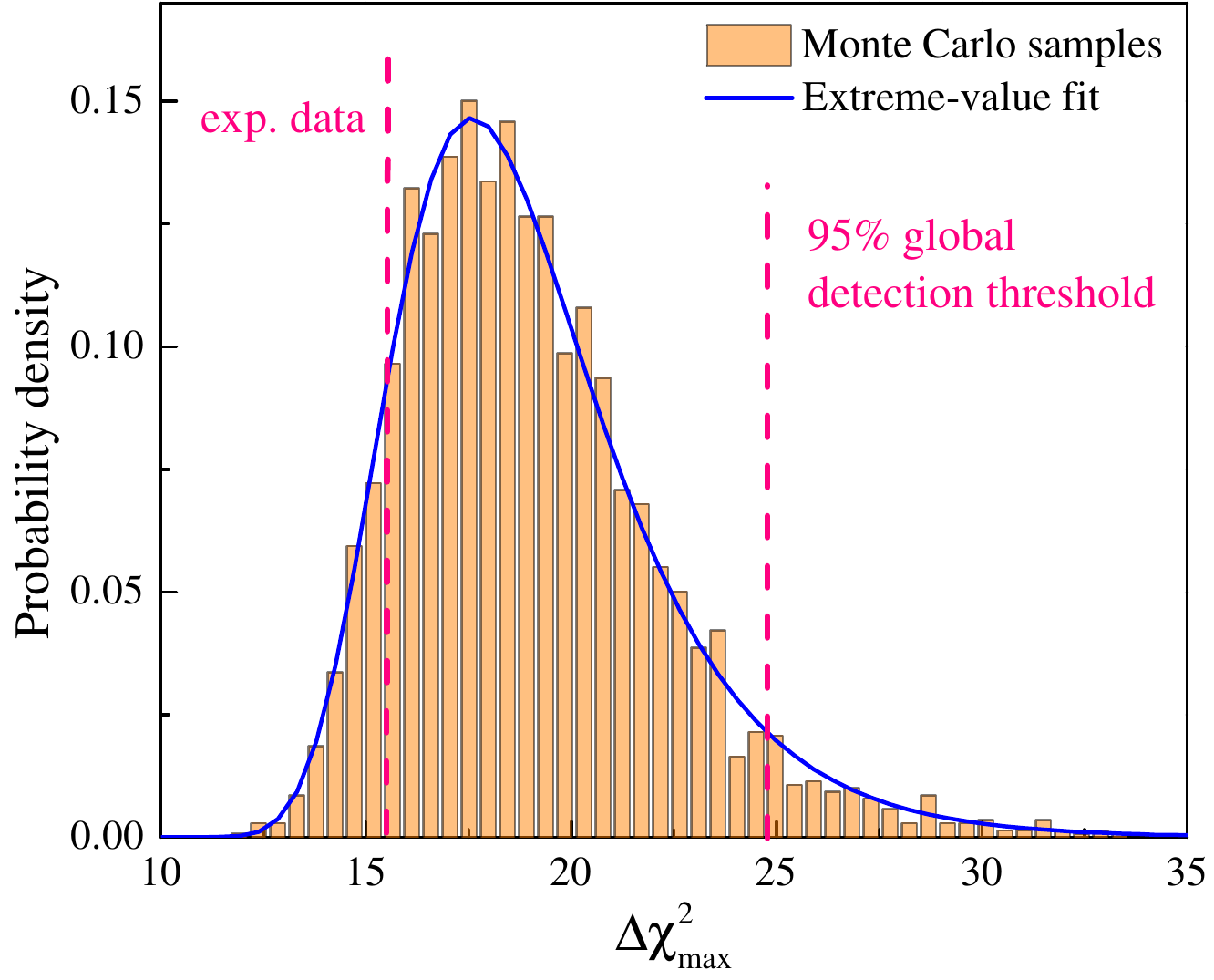}
 \caption{ 
  \small{For the isotope-independent template ($X=1$), probability density for the maximum periodogram value $\Delta\chi^2_{\max,\mathrm{MC}}$ from 3000 noise-only MC realizations (histogram). An extreme-value fit is shown for visualization only. Vertical lines mark the experimental maximum, $\Delta\chi^2_{\max,\mathrm{obs}}=15.56$, and the empirical 95th-percentile global detection threshold, $\Delta\chi^2_{\mathrm{th}}=24.79$. The global $p$-value is $0.895$. This value, as well as the threshold were computed directly from the cumulative counts of the simulated maxima. }}

    \label{fig:PDF(f)}
\end{figure}

Each independent MC dataset was processed using the same
analysis procedure as the experimental data. First,
the \textit{null} model of Eq.\,(\ref{eq:signal_model_null}) was fitted to the synthetic data.
For each template the complete frequency scan was then performed, with
all four parameters of Eq.\,(\ref{eq:signal_model_full}) fitted
at every frequency. The maximum periodogram value,
\begin{equation}
\Delta\chi^2_{\max,\mathrm{MC},X}
=
\max_f\Delta\chi^2_{\mathrm{MC},X}(f)\,,
\label{eq:MC_max}
\end{equation}
was recorded for each realization.

The resulting ensemble of maxima for each template provides the distribution
expected from random fluctuations in the absence of an
oscillating contribution to $R$. This distribution is shown in Fig.\,\ref{fig:PDF(f)}
for the isotope-independent case ($X=1$). Because the full frequency scan is
repeated for every MC realization, this procedure incorporates the look-elsewhere effect associated with searching over
multiple frequencies.


For each template the global $p$-value was calculated as the
fraction of noise-only MC realizations with a maximum
periodogram value equal to or greater than the corresponding
experimental maximum:
\begin{equation}
p_{\mathrm{global},X}
=
\frac{N(\Delta\chi^2_{\max,\mathrm{MC},X}
\geq\Delta\chi^2_{\max,\mathrm{obs},X})}{N_{\mathrm{MC},X}}\,.
\label{eq:global_pvalue}
\end{equation}
The 95th percentile of the MC distribution for each template
defines the global threshold $\Delta\chi^2_{\mathrm{th},X}$
for a 5\% false-alarm probability in the corresponding frequency
scan (Fig.\,\ref{fig:PDF(f)}). For $X=1$, with $N_{\mathrm{MC},1}=3000$ we obtained
$p_{\mathrm{global},1}\simeq0.895$, indicating that the largest peak
in Fig.\,\ref{fig:C(f)}b is consistent with noise under the \textit{null} model.
A summary of the three primary analyses is given in
Table\,\ref{tab:template_results}. The global \(p\)-values are evaluated separately for each model over the scanned frequency range.
\begin{table*}[t]
\caption{Candidate maxima, global noise-only thresholds and representative
95\% CL exclusion amplitudes for the three oscillation templates.
The latter refer to the averaged measurements, before correction
for finite acquisition time. The $f_{\rm cand}$ denotes the frequency
at which $\Delta\chi^2_X(f)$ is maximal. }

\label{tab:template_results}
\begin{ruledtabular}
\begin{tabular}{lcccccc}
Template & $f_{\rm cand}$ (Hz) &
\shortstack{$C_X(f_{\rm cand})$\\(mV/cm)} &
$\Delta\chi^2_{\max,\rm obs,X}$ & $\Delta\chi^2_{\rm th,X}$ &
$p_{\rm global,X}$ & \shortstack{$C_{95,X}$\\(mV/cm)} \\
\hline
Additive / proton & $5.8\times10^{-6}$ & 0.31 & 15.56 & 24.79 & 0.895 & 0.54 \\
Neutron & $5.8\times10^{-6}$ & 0.31 & 15.64 & 24.65 & 0.888 & 0.54 \\
Overall neutral current & $5.8\times10^{-6}$ & 0.31 & 15.64 & 24.67 & 0.891 & 0.54 \\
\end{tabular}
\end{ruledtabular}
\end{table*}

As evident from Table\,\ref{tab:template_results},
none of the observed periodogram maxima exceeds the
corresponding global detection threshold. Thus, no
statistically significant oscillatory signal is found
in any of the three models.

As a robustness check, we repeated the noise-only MC analysis for $X=1$, using fixed isotope-specific uncertainties for the fitting weights, \mbox{$w_i^{\mathrm{MC,alt}}=1/\sigma_{\mathrm{iso}(i)}^2$}, instead of the timestamp-associated experimental error bars. The resulting 95th-percentile threshold and global \(p\)-value were 22.86 and 0.762, compared with 24.79 and 0.895 in the primary ($X=1$) analysis. Both approaches yielded no significant oscillatory signal.

\subsection{Signal-injection simulations and detection probability}
\label{app:injection}

We proceed with evaluating the sensitivity to oscillations in $R$
through a second set of MC simulations for each template. Synthetic
datasets preserving the timestamps and isotope sequence of the
experimental data were generated according to
\begin{equation}
\begin{split}
R_{i,X}^{\mathrm{inj}}={}&a_{\mathrm{null}}+b_{\mathrm{null}}F(N_i)\\
 &+T_X(N_i)C_{\mathrm{inj}}\cos(2\pi f_{\mathrm{inj}}t_i
 +\phi_{\mathrm{inj}})+\eta_i\,.
\end{split}
\label{eq:MC_injection}
\end{equation}
Here, $C_{\mathrm{inj}}$ is the injected oscillation amplitude at the
reference isotope, $f_{\mathrm{inj}}$ the injected frequency, and
$\phi_{\mathrm{inj}}$ a randomized phase. The background noise
$\eta_i$ was generated using the same isotope-dependent Gaussian
distributions as in Eq.\,(\ref{eq:MC_null}); the fits retained the
original experimental error bars.

Each injected dataset was analyzed with the same frequency scan
as the experimental data, using the corresponding model $X$.
An injection was counted as detected when its maximum periodogram
value exceeded the empirical 95\% global threshold from the
corresponding noise-only MC analysis,
$\Delta\chi^2_{\mathrm{th},X}$ (Table\,\ref{tab:template_results}).
Details of the MC iterations and detection criterion for the
$X=1$ analysis are given in Appendix\,\ref{app:injection_details}.
The same procedure was followed for $X=n,G$.

For each combination of injected frequency and amplitude,
the detection probability was calculated as
\begin{equation}
P_{\mathrm{det},X}(C_{\mathrm{inj}},f_{\mathrm{inj}})
=\frac{N_{\mathrm{detected},X}}{N_{\mathrm{trials},X}}\,.
\label{eq:Pdet}
\end{equation}
Repeating the analysis over a range of injected amplitudes
produced a detection-probability curve at each frequency.
At each injected frequency, we determined $C_{95,X}(f)$ as
the amplitude yielding $P_{\mathrm{det},X}=0.95$. Since no
oscillation exceeded the corresponding global detection threshold
in our experimental data, this defines a 95\%-confidence-level
(CL) exclusion amplitude $C_{95,X}(f)$.

\begin{figure}[ht!]
    \centering
    \includegraphics[width=\columnwidth]{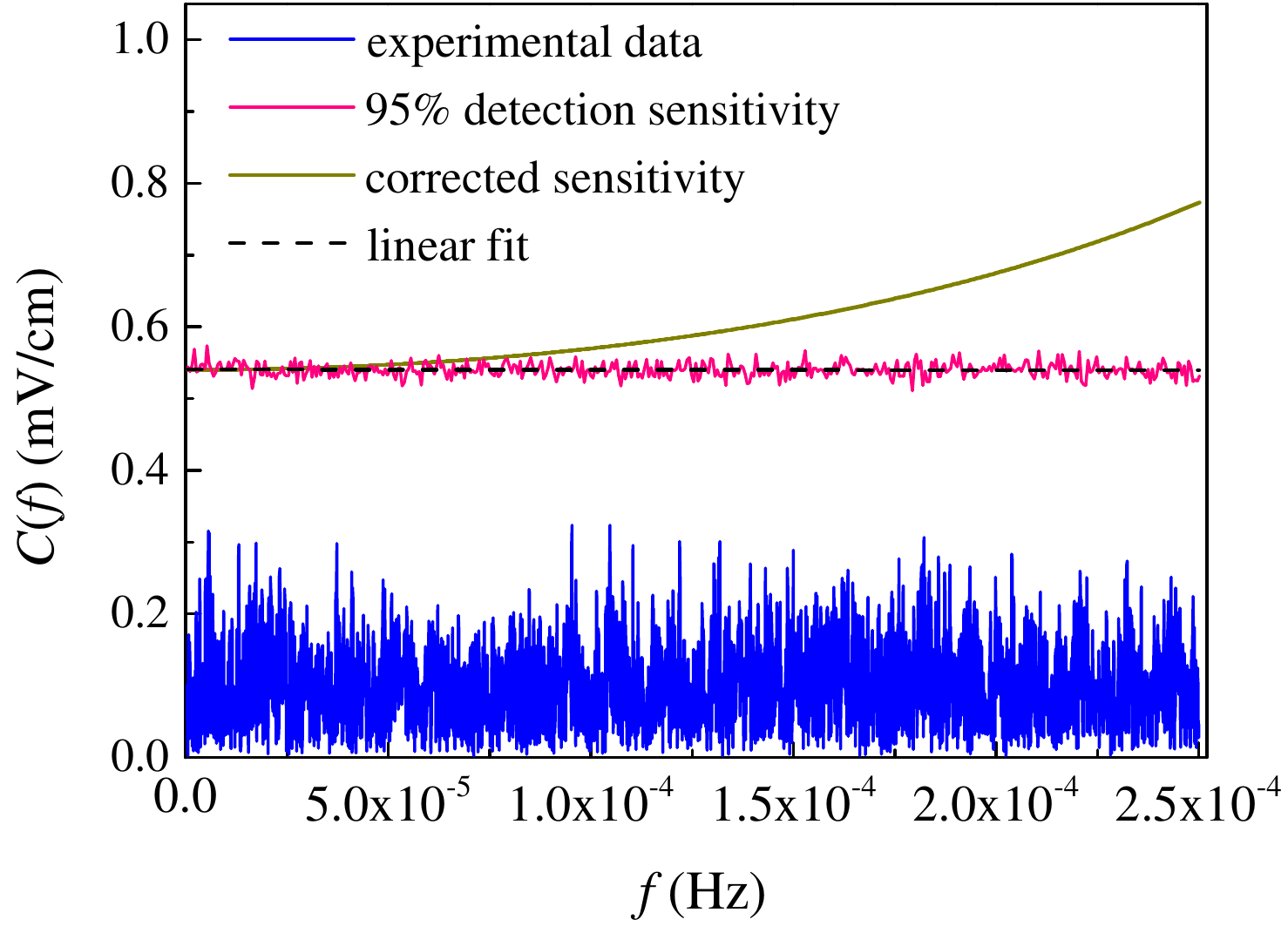}
    \caption{\small{For the isotope-independent template ($X=1$):
    experimental spectrum, 95\% CL exclusion amplitude $C_{95,1}(f)$
    obtained from signal-injection MC runs, and its linear fit.
    The physical-amplitude exclusion curve
    $C_{95,1}^{\mathrm{phys}}(f)$ is corrected for averaging over
    the acquisition interval according to
    Eq.\,(\ref{eq:averaging_response}). The frequency span is
    $5.62\times10^{-7}$ to $2.5\times10^{-4}$\,Hz. }}
    \label{fig:Limits}
\end{figure}

The analysis was carried out using MC runs of 300 trials
for each of the three models. The frequency range for
$C_{95,X}(f)$ reported here is $5.62\times10^{-7}$ to
$2.5\times10^{-4}$\,Hz. The treatment of the end points in the
probed frequency range is described in
Appendix\,\ref{app:injection_details}.
The resulting estimate of $C_{95,1}(f)$ is shown in
Fig.\,\ref{fig:Limits}. Linear fits to $C_{95,X}(f)$
give slopes of $-4.6\pm6.3$, $-3.1\pm6.6$, and
$-12.5\pm6.7$\,mV/(cm$\cdot$Hz), and intercepts
of $0.541\pm0.001$, $0.541\pm0.001$, and
$0.542\pm0.001$\,mV/cm, for $X=1,n,G$, respectively.
All three slopes are consistent with zero at the
$2\sigma$ level, and the fitted variations across
the probed frequency interval are small compared with
the mean sensitivity. We therefore adopt
\begin{equation}
C_{95,1}\simeq C_{95,n}\simeq C_{95,G}
\simeq0.54\,\mathrm{mV/cm}
\label{eq:common_sensitivity}
\end{equation}
as representative 95\% CL exclusion amplitudes over the probed interval.

Each reported value of $R$ was obtained by averaging 50
equally spaced measurements acquired over approximately
$\tau=1800\,\mathrm{s}$\,\cite{AntypasPRA2019}. Thus a sinusoidal
modulation at frequency $f$ is attenuated by the time-averaging
response\,\cite{OS2010}
\begin{equation}
H(f)\simeq\left|\operatorname{sinc}(\pi f\tau)\right|\,,
\label{eq:averaging_response}
\end{equation}
where $\operatorname{sinc}(x)=\sin(x)/x$. The 95\% CL exclusion
amplitude corresponding to the physical oscillation amplitude is
\begin{equation}
C_{95,X}^{\mathrm{phys}}(f)=\frac{C_{95,X}(f)}{H(f)}\,.
\label{eq:C95_physical}
\end{equation}
The correction is negligible at low frequencies, but
$H(f)\simeq0.70$ at $f=2.5\times10^{-4}$\,Hz. We therefore
obtain $C_{95,X}^{\mathrm{phys}}(f)$ values of approximately
$0.54$--$0.77$\,mV/cm across the reported frequency interval for
each template. 

Repeating the $X=1$ analysis with the simpler static
model $R=a+bN$ yielded a nearly identical sensitivity,
$C_{95,1}\simeq0.55$\,mV/cm. The model $a+bF(N)$, however, incorporates the SM nuclear
corrections and allows us to constrain isotope-independent
PNC contributions beyond the SM through the offset $a$.

\subsection{Search for sidereal modulation}
\label{sec:sidereal}

In addition to the broadband frequency search, we performed an analysis of possible modulations at the Earth's sidereal rotation
frequency and its second harmonic.

We considered the model
\begin{equation}
\begin{split}
R_i^{full}={}&a+bF(N_i)\\
&+A_1\cos(\Omega t_i)+B_1\sin(\Omega t_i)\\
&+A_2\cos(2\Omega t_i)+B_2\sin(2\Omega t_i)\,,
\end{split}
\label{eq:sidereal_model}
\end{equation}
where $\Omega=\Omega_\oplus=2\pi/(86164.09\,\mathrm{s})$
is the Earth's sidereal angular frequency.
The amplitudes of the two harmonics are
$C_\Omega=\sqrt{A_1^2+B_1^2}$ and
$C_{2\Omega}=\sqrt{A_2^2+B_2^2}$.
We performed separate fits of each harmonic, as well as a joint
fit of both harmonics, allowing the parameters $a$ and $b$
to readjust in every case.

The statistical significance was evaluated using the
improvement $\Delta\chi^2$ relative to the \textit{null} model,
following the procedure of Sec.\,\ref{app:null_MC}.
The local $p$-values were determined from 3000 noise-only
MC simulations at the specified frequencies,
using the isotope-dependent noise distributions and
experimental weights described above. The results are summarized
in Table\,\ref{tab:sidereal_results}.

\begin{table}[t]
\caption{\small{
Results of the sidereal and solar-day analysis.
The amplitudes $C_\Omega$ and $C_{2\Omega}$ are in mV/cm.
The reported local $p$-values refer to the indicated
single-harmonic or joint model, relative to the \textit{null} model.
}}
\label{tab:sidereal_results}
\begin{ruledtabular}
\begin{tabular}{llcccc}
 & Fit &
 $C_\Omega$ & $C_{2\Omega}$ &
 $\Delta\chi^2$ & $p$ \\
\hline
Sidereal & $\Omega$ only
    & 0.068 & --    & 0.56  & 0.767 \\
         & $2\Omega$ only
    & --    & 0.263 & 9.89  & 0.011 \\
         & Joint
    & 0.202 & 0.352 & 14.66 & 0.008 \\
\hline
Solar    & $\Omega$ only
    & 0.078 & --    & 0.54  & 0.779 \\
         & $2\Omega$ only
    & --    & 0.246 & 8.55  & 0.020 \\
         & Joint
    & 0.181 & 0.314 & 11.97 & 0.025 \\
\end{tabular}
\end{ruledtabular}
\end{table}

No statistically significant modulation was found at the
fundamental sidereal frequency. At twice the sidereal
frequency, the single-harmonic fit yielded
$C_{2\Omega}=0.263$\,mV/cm, with a local
$p$-value of  $\approx0.011$.
The simultaneous fit of both harmonics gave a joint
$p$-value of approximately $0.008$.

These results represent a weak hint of modulation at the $2\Omega$ frequency. However, a comparable feature appears when
the analysis is performed at the solar-day frequency $\Omega_{\mathrm{sol}}=2\pi/(86400\,\mathrm{s})$ (see Table\,\ref{tab:sidereal_results}).
The separation between the second harmonics of the
sidereal and solar-day frequencies is
$6.34\times10^{-8}$\,Hz, a factor of 2.6 smaller than
the frequency resolution of the dataset,
$1/T\simeq1.66\times10^{-7}$\,Hz.
Therefore, the available measurements do not
distinguish a sidereal modulation from a
solar-day variation.

The quoted local \(p\)-values are evaluated under a Gaussian-noise model and do not incorporate potential time-dependent experimental systematics,  arising, for example, due to daily variations in environmental conditions that affect the apparatus stability. We therefore regard the $2\Omega$ modulation as a weak hint, rather than evidence of a cosmic signal. The broadband search reveals no globally significant oscillatory contribution.

\section{Phenomenological interpretation}
\label{sec:interpretation}

We first interpret the three exclusion amplitudes $C_{95,X}$
($X=1,n,G$) in
terms of effective interactions; specific microscopic models are
considered separately in Sec.\,\ref{sec:fundamental}. We use the
reference isotope $^{174}$Yb ($N_\star=104$), for which the
oscillation templates are all normalized to unity. In the static
\textit{null} model its weak-interaction contribution is
\begin{equation}
R_\star=b_{\mathrm{null}}F(104)\simeq23.68\,\mathrm{mV/cm}\,,
\label{eq:Rstar}
\end{equation}
with $Q_\star=Q_W(104)\simeq-97.89$. To derive the limits below, we use the fitted value of
$b_{\mathrm{null}}$ and $C_{95,X}^{\mathrm{phys}}(f)$
[Eq.\,(\ref{eq:C95_physical})], considering each interaction
separately. The statistical uncertainty in $b_{\mathrm{null}}$ (14\%),
as well as uncertainties in the atomic and nuclear
coefficients, is not included in the limits.

\subsection{Modulation of the neutral-current strength}
\label{sec:GNC_result}
Combining Eqs.\,(\ref{eq:GNC_effective}) and (\ref{eq:zeta_G})
with the definition of the measured ratio $R$, an overall
modulation of the neutral-current interaction induces
$\delta R_G(N,t)=b_{\mathrm{null}}F(N)\epsilon_G(t)$.
The fractional modulation of the neutral-current strength probed
in the experiment is thus
\begin{equation}
|\epsilon_G|_{95}(f)
=\left|\frac{\delta G_{\rm NC}^{\rm eff}}
 {G_F}\right|_{95}
=\frac{C_{95,G}^{\mathrm{phys}}(f)}{|R_\star|}\,.
\label{eq:epsilon_G_limit}
\end{equation}
With $C_{95,G}\simeq0.54$\,mV/cm, the limit to the fractional
modulation is approximately
$2.3\%/H(f)$, increasing to about 3.3\% at the upper end of the
frequency interval. Assuming no static contribution beyond the SM ($a=0$),
the measured ratio for $^{174}$Yb ($R\simeq23.8$\,mV/cm)
can be used for normalization, yielding the same rounded
limit of 2.3\% at low frequencies. This constraint does not rely on a calculation of the atomic
coefficient $k_{\mathrm{at}}$ in Eq.\,(\ref{eq:zeta_compact}).

\subsection{Oscillating weak proton and neutron couplings}
\label{sec:C1_results}
If the modulation is instead due to an oscillating weak charge, normalizing to the measured SM amplitude at the
reference isotope yields, within the common-overlap approximation,
\begin{equation}
|\delta Q_W(N_\star)|_{95}\simeq
 |Q_\star|\frac{C_{95,X}^{\mathrm{phys}}(f)}{|R_\star|}\,,
\label{eq:deltaQ_limit}
\end{equation}
where $X=1$ or $n$ for the proton- or neutron-only cases.
We obtain $|\delta Q_W(N_\star)|_{95}\simeq2.23/H(f)$.
From Eq.\,(\ref{eq:delta_QW_C1}), considering a variation in one
coefficient at a time, we obtain
\begin{align}
|\delta C_{1p}|_{95}(f)&\simeq
 \frac{|Q_\star|}{2Z}\frac{C_{95,1}^{\mathrm{phys}}(f)}
 {|R_\star|}\,,\label{eq:C1p_limit}\\
|\delta C_{1n}|_{95}(f)&\simeq
 \frac{|Q_\star|}{2N_\star}\frac{C_{95,n}^{\mathrm{phys}}(f)}
 {|R_\star|}\,.\label{eq:C1n_limit}
\end{align}
The resulting limits are $1.59\times10^{-2}/H(f)$ and
$1.07\times10^{-2}/H(f)$, respectively. Equivalently, the latter
corresponds to an oscillation of the weak charge per neutron of
about $2.15\times10^{-2}/H(f)$ in magnitude. 

From Eq.\,(\ref{eq:L_AV}), we obtain a limit on the
amplitude of the oscillating contact-interaction coefficient
\begin{equation}
\lambda_{ej,95}(f)=\frac{G_F}{\sqrt{2}}
 |\delta C_{1j}|_{95}(f)\,.
\label{eq:lambda_en}
\end{equation}
Using $G_F\simeq1.1664\times10^{-5}$\,GeV$^{-2}$\,\cite{PDG2026},
we obtain
$\lambda_{ep,95}\simeq1.31\times10^{-7}/H(f)$\,GeV$^{-2}$ and
$\lambda_{en,95}\simeq8.85\times10^{-8}/H(f)$\,GeV$^{-2}$.
A comparison of these oscillating-interaction limits with
static weak-charge determinations should distinguish a time-dependent
coefficient from a static one\,\cite{AntypasPRA2019}.

\subsection{Oscillating parity-odd electron interactions}
\label{sec:electron_result}

We use the exclusion curve $C_{95,1}^{\mathrm{phys}}(f)$ of Fig.\,\ref{fig:Limits} to constrain the parity-odd interactions of Eq.\,(\ref{eq:theory_b0},\ref{eq:theory_PS_h_eta},\ref{eq:theory_PS_h_zeta}). The corresponding limit to the
magnitude of the PNC E1 amplitudes of Eq.\,(\ref{eq:theory_conversion},\ref{eq:theory_PS_eta},\ref{eq:theory_PS_zeta}) is
$|\delta\zeta|_{\mathrm{}}=\beta C_{95,1}^{\mathrm{phys}}(f)$.

Using the atomic structure coefficient
$K_{\mathrm{PNC}}^{\mathrm{Yb}}$ calculated in\,\cite{RobertsPRD2014}, we define an equivalent
interaction-energy limit
\begin{equation}
 \mathcal{S}_{95}(f)=
 \frac{\beta C_{95,1}^{\mathrm{phys}}(f)}
 {|K_{\mathrm{PNC}}^{\mathrm{Yb}}|}\,.
 \label{eq:interaction_sensitivity}
\end{equation}
With $\beta=2.24(12)\times10^{-8}\,ea_0/(\mathrm{V/cm})$\,\cite{BowersPRA1999,StalnakerPRA2006}
and $|K_{\mathrm{PNC}}^{\mathrm{Yb}}|=8(2)\times10^{-6}$\,a.u.\,\cite{RobertsPRD2014}, we obtain
\begin{equation}
 \mathcal{S}_{95}(f)=
 7.6\times10^{-14}\,\mathrm{GeV}\,
 \frac{C_{95,1}^{\mathrm{phys}}(f)}{1\,\mathrm{mV/cm}}\,.
 \label{eq:interaction_conversion}
\end{equation}

The uncertainties in $\beta$ and $K_{\mathrm{PNC}}^{\mathrm{Yb}}$
(about 5\% and 25\%, respectively) are not incorporated in the
statistical limit quoted here.

For the temporal component of a PV field,
$b_0(t)=b_{0,\mathrm{osc}}\sin(2\pi ft)$, the limit to the
electron coupling is
\begin{equation}
 |b_{0,\mathrm{osc}}^e|_{\mathrm{}}(f)=\mathcal{S}_{95}(f)\,.
 \label{eq:b0_dynamic_sensitivity}
\end{equation}
Over the reported frequency interval, this corresponds to
$|b_{0,\mathrm{osc}}^e|_{\mathrm{}}\simeq
(4.1\text{--}5.9)\times10^{-14}\,\mathrm{GeV}$.

The same data can be interpreted in terms of the two PS
interactions of Sec.\,\ref{sec:theory}. The related PS coupling limits are given by

\begin{equation}
 |\eta|_{\mathrm{}}(f)
 =\frac{\mathcal{S}_{95}(f)}{hf}, \,\,\,
 |\zeta_{\mathrm{PS}}|_{\mathrm{}}(f)
=\frac{2\mathcal{S}_{95}(f)}{hf}\,.
 \label{eq:eta_zeta_sensitivity}
\end{equation}

\noindent Within the reported frequency range,
the resulting constraints are in the range
\begin{equation*}
\begin{aligned}
|\eta| &\simeq
(1.8\times10^{16}-5.7\times10^{13})\,,\\
|\zeta_{\mathrm{PS}}| &\simeq
(3.5\times10^{16}-1.2\times10^{14})\,.
\end{aligned}
\end{equation*}
The amplitude of the PS field is already absorbed into these limits [see Eq.\,(\ref{eq:theory_PS_h_eta},\ref{eq:theory_PS_h_zeta})].

\subsection{Static pseudovector interaction}
\label{sec:static_PV}

The isotope dependence of PNC provides a complementary test
of a static PV coupling to electrons. As
discussed in Sec.\,\ref{app:data}, the SM
contribution, including the leading nuclear effects,
is described by the term $bF(N)$ in the \textit{null} model
[Eq.\,(\ref{eq:signal_model_null})], with an additional, beyond-SM
contribution being represented
by the parameter $a$.

For a static PV interaction, the induced PNC amplitude is
$\delta\zeta_{\mathrm{PV}}=K_{\mathrm{PNC}}^{\mathrm{Yb}}b_0^e$
[Eq.\,(\ref{eq:theory_conversion})]. With $R=-\zeta/\beta$,
the respective contribution to the measured ratio is
\begin{equation}
a=-\frac{K_{\mathrm{PNC}}^{\mathrm{Yb}}}{\beta}b_0^e\,.
\label{eq:static_offset}
\end{equation}
\noindent Fitting the \textit{null} model to the experimental data
yielded $a_{\mathrm{null}}=(0.1\pm3.2)$\,mV/cm,
consistent with zero. We can write for the static coupling:
%
\begin{equation}
|b_0^e|=
\frac{\beta |a|}{|K_{\mathrm{PNC}}^{\mathrm{Yb}}|}\,,
\label{eq:b0_static_conversion}
\end{equation}
\noindent from which we obtain a limit at the $2\sigma$ confidence level: 
\begin{equation}
|b_0^e|\lesssim4.9\times10^{-13}\,\mathrm{GeV}\,.
\label{eq:b0_static_estimate}
\end{equation}
This is a statistical-only estimate,
which does not include uncertainties associated with
the atomic-structure coefficient.
This improves the earlier Yb-specific bound of
$2\times10^{-12}$\,GeV\,\cite{RobertsPRD2014}, but is weaker
than the direct Dy constraint of $7\times10^{-15}$\,GeV\,\cite{RobertsPRL2014}. The comparison with limits
on a cosmic PV field is discussed in Sec.\,\ref{sec:PV_cosmic}.

\begin{table*}[t]
\caption{Phenomenological 95\% CL exclusion
limits on oscillating interactions, calculated from the value
$C_{95,X}\simeq0.54$\,mV/cm. The high-frequency column corresponds to
$H(2.5\times10^{-4}\,\mathrm{Hz})\simeq0.699$. Uncertainties in the conversion coefficients are not included. The static limit is
given separately in Eq.\,(\ref{eq:b0_static_estimate}). }
\label{tab:phenomenological_limits}
\begin{ruledtabular}
\begin{tabular}{llcc}
Quantity & Template & Low frequency ($H\simeq1$) & $2.5\times10^{-4}$\,Hz \\
\hline
$|\delta G_{\rm NC}^{\rm eff}/G_F|$ & $G$ & $2.3\times10^{-2}$ & $3.3\times10^{-2}$ \\
$|\delta Q_W(N_\star)|$ & $1$ or $n$ (separate) & 2.23 & 3.19 \\
$|\delta C_{1p}|$ & $1$ & $1.59\times10^{-2}$ & $2.28\times10^{-2}$ \\
$|\delta C_{1n}|$ & $n$ & $1.07\times10^{-2}$ & $1.54\times10^{-2}$ \\
$\lambda_{ep}$ (GeV$^{-2}$) & $1$ & $1.31\times10^{-7}$ & $1.88\times10^{-7}$ \\
$\lambda_{en}$ (GeV$^{-2}$) & $n$ & $8.85\times10^{-8}$ & $1.27\times10^{-7}$ \\
$|b_{0,\mathrm{osc}}^e|$ (GeV) & $1$ & $4.1\times10^{-14}$ & $5.9\times10^{-14}$ \\
\end{tabular}
\end{ruledtabular}
\end{table*}

\section{Possible fundamental interactions}
\label{sec:fundamental}

The above results constrain temporal variations of the PNC
interaction regardless of their microscopic origin.
In this section we consider examples of underlying interactions.
\subsection{Interaction of a scalar field with the $Z$ boson}
\label{sec:Z_mass}

We first interpret the limit on the fractional modulation of
the effective neutral-current strength
[Eq.\,(\ref{eq:epsilon_G_limit})] in terms of a scalar
interaction with the $Z$ boson.

Consider a spatially uniform oscillating scalar field $\phi$ that
modulates the $Z$-boson mass while leaving its couplings to
fermions unchanged. At low-momentum transfer ($|q^2|\ll M_Z^2$), the
$Z$-boson propagator scales as
$(q^2-M_Z^2)^{-1}\simeq-M_Z^{-2}$.
Writing $M_Z(t)=M_Z+\delta M_Z(t)$, we have from
Eq.\,(\ref{eq:GNC_effective})
\begin{equation}
1+\epsilon_G(t)=\frac{M_Z^2}{M_Z^2(t)}\,.
\end{equation}
For $|\delta M_Z|\ll M_Z$, this gives
\begin{equation}
\epsilon_G(t)\simeq-2\frac{\delta M_Z(t)}{M_Z}\,.
\label{eq:Z_mass_variation}
\end{equation}
The limit on the overall neutral-current modulation
[Eq.\,(\ref{eq:epsilon_G_limit})] then implies
\begin{equation}
\left|\frac{\delta M_Z}{M_Z}\right|_{95}
 =\frac{C_{95,G}^{\mathrm{phys}}(f)}{2|R_\star|}
 \simeq\frac{1.14\times10^{-2}}{H(f)}\,.
\label{eq:Z_mass_bound}
\end{equation}
For illustration, we consider the mass
parametrization $M_Z(\phi)=M_Z[1+d_Z\phi]$,
where $\phi=\phi_0\cos(2\pi ft+\varphi)$.
The limit is on 
$|d_Z|\phi_0\simeq1.14\times10^{-2}/H(f)$.
For a scalar dark-matter field in natural units
($\hbar=c=1$), the rms oscillation amplitude is
$\sqrt{\langle\phi_0^2\rangle}=\sqrt{2\rho_\phi}/m_\phi$,
with $m_\phi=2\pi f$. Taking $\rho_\phi=0.4$\,GeV/cm$^3$
as the local dark-matter density\,\cite{CatenaJCAP2010}
and assuming a fixed field amplitude equal to its rms
value, we find
\begin{equation}
|d_Z|_{95}\simeq
\frac{1.9\times10^{-5}}{H(f)}\frac{f}{\mathrm{Hz}}
\,\mathrm{GeV}^{-1}\,.
\label{eq:dZ_numeric}
\end{equation}
The field coherence time is much longer than the duration
of our experiment. Averaging the detection probability shown in
Fig.~\ref{fig:C95fit} over the Rayleigh distribution of field
amplitudes~\cite{CentersNatCommun2021}, we find that the
limit on $d_Z$ is weakened by a factor of approximately 3.3.

One may also consider a quadratic scalar interaction in the
parametrization $M_Z(\phi)=M_Z[1+d_Z^{(2)}\phi^2]$. It yields a
constant shift and an oscillation at twice the field frequency,
of fractional mass amplitude $|d_Z^{(2)}|\phi_0^2/2$.
Equation\,(\ref{eq:Z_mass_bound}) then constrains
$|d_Z^{(2)}|\phi_0^2$ at $m_\phi=\pi f$, where $f$ is the
frequency of the PNC modulation, rather than the field
frequency. The time-independent part is absorbed into the
static coefficient. 

The same oscillation of the $Z$-boson mass would affect the
parity-conserving part of the electron--nucleon interaction.
In particular, the weak-interaction contribution to the hydrogen
hyperfine interval has been calculated in
Refs.\,\cite{EidesZhfsPhysRevA.53.2953,IEIDES200163}.
Frequency comparisons involving hydrogen masers and optical
references, or a cavity, such as those in
Ref.\,\cite{KennedyPhysRevLett.125.201302}, could provide higher sensitivity to an oscillating $Z$ mass. A dedicated
analysis of clock data will be presented elsewhere.
The present atomic PNC
result provides a separate probe of the parity-violating
neutral-current interaction. 

Stronger constraints on linear and quadratic $\phi$--$Z$
interactions have been obtained from Big Bang
nucleosynthesis\,\cite{StadnikFlambaum2015}, but they are model dependent. A fit to the $Z$ line shape measured at LEP gives
$|\delta M_Z|/M_Z\leq1.41\times10^{-3}$ (95\% CL) for an oscillating $Z$
mass\,\cite{BauerChakraborti2026}. In one of the models considered there, the
scalar field couples to the kinetic terms of the electroweak gauge fields. The
$Z$ mass and couplings then vary together, so that at tree level the strength of
the neutral-current interaction at low momentum transfer is unchanged, and atomic
PNC is affected only through the weak mixing angle. This differs from the
parametrization used here, in which only the $Z$ mass varies.

\begin{table*}[!t]
\caption{Illustrative translations into model parameters.
The entries correspond to low frequency ($H\simeq1$); at other
frequencies the representative limits scale as $1/H(f)$.
The field frequency for the quadratic coupling is half the PNC
modulation frequency. The interactions are considered individually.
The ALP--electron coupling limit does not include
stochastic fluctuations of the field amplitude. }
\label{tab:fundamental_limits}
\begin{ruledtabular}
\begin{tabular}{lll}
Interpretation & Parameter combination & 95\% CL limit \\
\hline
SM $Z$ mass modulation & $|\delta M_Z|/M_Z$ & $1.14\times10^{-2}$ \\
Linear $\phi$--$Z$ mass coupling & $|d_Z|\phi_0$ & $1.14\times10^{-2}$ \\
Quadratic $\phi$--$Z$ mass coupling & $|d_Z^{(2)}|\phi_0^2$ & $2.28\times10^{-2}$ \\
Neutron contact interaction & $|\phi_0/\Lambda_\phi|$ & $1.07\times10^{-2}$ \\
New mediator, neutron coupling & $|\delta(g_A^e g_V^n/M_{Z'}^2)|$
& $8.85\times10^{-8}$\,GeV$^{-2}$ \\
Mixed mediators, neutron coupling & $|g_A^e g_V^n\mu\phi_0/(M_X^2M_Y^2)|$
& $8.85\times10^{-8}$\,GeV$^{-2}$ \\
Oscillating laboratory PV & $|b_{0,\rm osc}^e|$ & $4.1\times10^{-14}$\,GeV \\
ALP--electron ($\rho_\phi=0.4$\,GeV/cm$^3$) & $|g_{ae}|$ & $1.7\times10^4$ \\
\end{tabular}
\end{ruledtabular}
\end{table*}

\subsection{Oscillating interactions mediated by new bosons}
\label{sec:new_mediators}

The neutron-only analysis may be interpreted in
terms of an effective interaction involving a spin-zero field
$\phi$ and the electron-axial and neutron-vector currents:
\begin{equation}
\mathcal L_{en}^{\rm eff}=
\frac{G_F}{\sqrt{2}}\frac{\phi(t)}{\Lambda_\phi}
 (\bar e\gamma^\mu\gamma^5 e)(\bar n\gamma_\mu n)\,.
\label{eq:phi_contact}
\end{equation}
Here $\Lambda_\phi$ is a scale describing the effective coupling. In the normalization of
Eq.\,(\ref{eq:lambda_en}), the magnitude of the neutron coefficient
modulation is $|\delta C_{1n}|=|\phi/\Lambda_\phi|$.
Thus the limit to the peak modulation is
\begin{equation}
\left|\frac{\phi_0}{\Lambda_\phi}\right|_{95}
\simeq\frac{1.07\times10^{-2}}{H(f)}\,.
\label{eq:phi_contact_bound}
\end{equation}
A proton current instead of a neutron current gives the
corresponding proton-template constraint in
Table\,\ref{tab:phenomenological_limits}. This is a low-energy
parametrization of an oscillating four-fermion interaction; it
does not by itself specify the mediator or its other interactions.

One possible microscopic origin is exchange of a new boson
$Z'$ coupled to the electron axial current and nucleon vector
current, whose mass or vertices depend on $\phi$. For a
neutron-vector coupling $g_V^n$ and an electron-axial coupling
$g_A^e$, the contact coefficient is proportional to
$g_A^e g_V^n/M_{Z'}^2$ (with the coupling convention chosen
accordingly). The neutron result tests
\begin{equation}
\left|\delta\left(\frac{g_A^e g_V^n}{M_{Z'}^2}\right)\right|_{95}
\simeq\lambda_{en,95}(f)\,.
\label{eq:Zprime_limit}
\end{equation}
For fixed vertices and a small mass modulation, the oscillatory
coefficient is $-2(g_A^e g_V^n/M_{Z'}^2)\delta M_{Z'}/M_{Z'}$.
If instead the field changes a vertex, the corresponding change
in the product of couplings enters Eq.\,(\ref{eq:Zprime_limit}).
The same reasoning applies to a field-dependent $Z$ vertex
(e.g. a four-leg $\phi Z\bar e e$ or $\phi Z\bar n n$ vertex),
but its matching and possible accompanying parity-conserving
terms depend on the Lorentz and electroweak structure of the
operator.

In the nonrelativistic limit, the exchange of a $Z'$ boson with the couplings
$g_A^e$ and $g_V^n$ gives a parity-odd potential proportional to
\mbox{$g_A^e g_V^n\,\bm\sigma_e\cdot\{\bm p_e,e^{-M_{Z'}r}/r\}$}, where $\bm\sigma_e$ and
$\bm p_e$ are the electron spin and momentum operators and $r$ is the
electron--neutron distance (in natural units, neglecting the neutron velocity).
This is the potential $V_{12+13}$ in the classification of exotic spin- and
velocity-dependent interactions reviewed in Ref.\,\cite{CongRMP2025}. In that
review, the most stringent individual constraints on a static $g_A^e g_V^n$ for
interaction ranges between $2.1\times10^{-19}$\,m and 3\,mm come from the earlier
analysis of the present Yb data combined with Cs results\,\cite{AntypasNP2019}.
Here we constrain an oscillating part of this interaction.

If the field modulates only the mass of the $Z'$, a static contribution of the
same form is also present. The measured PNC amplitude in Cs limits the latter to
$|g_A^eg_V^N|/M_{Z'}^2<3.9\times10^{-8}$\,GeV$^{-2}$, where
$g_V^N=(Ng_V^n+Zg_V^p)/A$\,\cite{DzubaPRL2017}. For a coupling to neutrons only,
this corresponds to $|g_A^eg_V^n|/M_{Z'}^2<6.7\times10^{-8}$\,GeV$^{-2}$. An
oscillating part at the level of Eq.\,\eqref{eq:Zprime_limit} would then require
$|\delta M_{Z'}|/M_{Z'}\gtrsim0.7$, beyond the small modulation assumed here. The
present data are therefore more relevant to interactions without a static part,
such as a vertex proportional to $\phi$ or the mixing considered next.

Another possibility is a field-induced mixing between two
massive spin-one mediators, $X_\mu$ and $Y_\mu$,
with interaction terms in a low-energy description
\begin{equation}
\begin{split}
\mathcal L_{\rm int}={}&g_A^e X_\mu\bar e\gamma^\mu\gamma^5e
+g_V^n Y_\mu\bar n\gamma^\mu n\\
&+\mu\phi X_\mu Y^\mu\,.
\end{split}
\label{eq:AV_mixing}
\end{equation}
For small mixing, $|\mu\phi|\ll M_X M_Y$, and in the contact
limit, the oscillating electron--neutron coefficient has
magnitude $|g_A^e g_V^n\mu\phi|/(M_X^2 M_Y^2)$
to leading order. Accordingly,
\begin{equation}
\left|\frac{g_A^e g_V^n\mu\phi_0}{M_X^2M_Y^2}\right|_{95}
\simeq\frac{8.85\times10^{-8}\,\mathrm{GeV}^{-2}}{H(f)}\,.
\label{eq:AV_mixing_limit}
\end{equation}

We use this two-mediator model as our main example, because the interaction
vanishes for $\phi=0$ and is thus not subject to the static limits. The couplings
in Eq.\,\eqref{eq:AV_mixing} conserve charge conjugation ($C$) and parity ($P$) if
$X$, $Y$ and $\phi$ have $J^{PC}=1^{++}$, $1^{--}$ and $0^{--}$, respectively.
Parity is then violated only in the presence of the background field. The same
symmetries forbid couplings linear in $\phi$ to $\bar ee$ and to
$F_{\mu\nu}F^{\mu\nu}$, which would modulate the electron mass and the
fine-structure constant and thus the frequencies of atomic clocks. The SM weak
interaction violates $C$ and $P$ and can induce such couplings through radiative
corrections, which we have not calculated.

Equations\,\eqref{eq:Zprime_limit} and \eqref{eq:AV_mixing_limit} hold for
mediators with a range much shorter than the nuclear radius, that is, with masses
well above 30\,MeV. For the exchange of a single lighter boson, the calculations
of Ref.\,\cite{DzubaPRL2017} for the same Yb transition show that the PNC
amplitude at fixed $g_A^eg_V^n/M_{Z'}^2$ is reduced to approximately 0.9, 0.6 and 0.2 of its
contact value for $M_{Z'}=100$, 10 and 1\,MeV, respectively. The limit in
Eq.\,\eqref{eq:Zprime_limit} is weakened by the inverse of these factors. For the
mixing model with $M_X=M_Y=10$\,MeV, we estimate a factor of approximately 0.5,
so that the present limit corresponds to
$|g_A^eg_V^n\mu\phi_0|/(M_XM_Y)\approx2\times10^{-11}$. For comparison,
neutron--lead scattering gives $|g_V^n|\lesssim2\times10^{-3}$ at this
mass\,\cite{FengPRD2017}. Other constraints on the mediators, for example from
rare decays, beam-dump experiments, supernovae and cosmology, depend on their
remaining couplings and are not evaluated here. We therefore do not claim that a
particular range of masses and couplings is allowed. For a mediator coupled to
both protons and neutrons, the isotope dependence is a combination of the two
corresponding templates.



\subsection{Pseudovector cosmic background}
\label{sec:PV_cosmic}

The electron-axial interaction in Eq.\,(\ref{eq:theory_b0}) is
the temporal part, in the laboratory or atomic rest frame, of
an interaction of a four-vector background $b_\mu^e$ with
the electron axial current. Our results for $b_{0,\rm osc}^e$
[Eq.\,(\ref{eq:b0_dynamic_sensitivity})] and the static $b_0^e$
[Eq.\,(\ref{eq:b0_static_estimate})] constrain that temporal
component directly under the respective single-interaction
assumptions. They require no assumption of a vanishing spatial
background in a preferred cosmic frame.

If a four-vector background is purely temporal in a specified inertial frame, the
motion of Earth in that frame at velocity $\bm v$ generates spatial components of
order $(|\bm v|/c)\,|b_0^e|$ in the laboratory. These components couple to the
electron spin and can be detected with a torsion pendulum. For a static
background, an indirect limit of about $2\times10^{-27}$\,GeV was quoted in
Ref.\,\cite{RobertsPRD2014}, based on the torsion-pendulum data of
Ref.\,\cite{HeckelPRD2008}. For an oscillating background, a limit of
$3.8\times10^{-31}$\,GeV (95\% CL) on the amplitude of the electron-spin
interaction was obtained for frequencies of $10^{-8}$ to
$10^{-4}$\,Hz\,\cite{TerranoPRL2019}. With $|\bm v|/c\sim10^{-3}$, we estimate that
this corresponds to $|b_{0,\rm osc}^e|\sim4\times10^{-28}$\,GeV for a background
that is purely temporal in the Galactic or cosmic-microwave-background frame.
Both values are about 14 orders of magnitude below the direct limits given here.
They depend on the assumed frame and on the absence of other spin couplings,
whereas the present limits apply to the temporal component in the laboratory
without these assumptions. The electron--nucleon interactions of
Sec.\,\ref{sec:new_mediators} are not subject to this comparison, because there
the electron couples to the current of the nucleons, which are at rest in the
laboratory, and not to a cosmic four-vector.

The sidereal analysis of Sec.\,\ref{sec:sidereal} does not depend on the
microscopic mechanism. The possible second-harmonic feature cannot be
distinguished from a solar-day variation with the present data. We do not derive
a limit on a tensor background, because this requires a calculation of the
orientation-dependent atomic response. At high energy, a search for sidereal,
solar-day and annual modulation of the left--right asymmetry in
$e^+e^-\rightarrow Z$ events recorded with the SLD detector gave a limit of
$8.6\times10^{-3}$ (95\% CL, statistical) on the sidereal
amplitude\,\cite{ChungArXiv2026}, approximately 6\% of the asymmetry itself.

\subsection{Axionlike field coupling to electrons}
\label{sec:ALP}

The PS interactions considered in
Sec.\,\ref{sec:electron_theory} can be interpreted in terms
of an ALP coupling to electrons.
The corresponding interaction Lagrangians introduced
in Ref.\,\cite{RobertsPRL2014} are, in natural units,
\begin{align*}
\mathcal L_{\mathrm{PS},\eta}
&=\eta(\partial_\mu\varphi)
\bar e\gamma^\mu\gamma^5e\,,\\
\mathcal L_{\mathrm{PS},\zeta}
&=-i\zeta_{\mathrm{PS}}m_e\varphi\bar e\gamma^5e\,,
\end{align*}
where $\varphi(t)=\cos(\omega_\phi t)$ and the field
amplitude is absorbed into $\eta$ and $\zeta_{\mathrm{PS}}$.

The derivative ALP--electron interaction is conventionally
expressed as\,\cite{DiLuzioPRL2020}
\begin{equation}
\mathcal L_{ae}=
\frac{g_{ae}}{2m_e}(\partial_\mu\phi)
\bar e\gamma^\mu\gamma^5e\,,
\label{eq:ALP_L}
\end{equation}
where $g_{ae}$ is the dimensionless ALP--electron coupling
constant. Writing the oscillating ALP field as
$\phi(t)=\phi_0\varphi(t)$, comparison of the derivative
Lagrangians and use of the relation
$\zeta_{\mathrm{PS}}=2\eta$ (see
Sec.\,\ref{sec:electron_theory}) yield
\begin{equation}
\eta=\frac{g_{ae}\phi_0}{2m_e},\qquad
\zeta_{\mathrm{PS}}=\frac{g_{ae}\phi_0}{m_e}\,.
\end{equation}
Using Eq.\,(\ref{eq:eta_zeta_sensitivity}), we obtain
\begin{equation}
|g_{ae}|_{95}
=\frac{2m_e\mathcal S_{95}(f)}{\omega_\phi\phi_0}\,.
\label{eq:gae_limit}
\end{equation}

Assuming a fixed ALP field amplitude equal to its rms
value, and taking
$\rho_\phi=0.4$\,GeV/cm$^3$, we obtain
\begin{equation}
|g_{ae}|_{95}\simeq
\frac{1.7\times10^4}{H(f)}\,.
\label{eq:gae_numeric}
\end{equation}
As discussed in Sec.~\ref{sec:Z_mass}, accounting for
the stochastic field amplitude weakens the limit on
$g_{ae}$ by a factor of approximately 3.3.

This limit is considerably weaker than those obtained
from spin-polarized torsion-pendulum experiments
($|g_{ae}|\lesssim 3\times10^{-10}$ over much of the
frequency range considered here)\,\cite{TerranoPRL2019}
and astrophysical studies
($|g_{ae}|<1.5\times10^{-13}$)\,\cite{StranieroAA2020}.

The limits on the interaction parameters derived in
Sec.~V are summarized in Table\,\ref{tab:fundamental_limits}.

\section{Conclusions}
\label{sec:conclusions}

We excluded fractional oscillations of the neutral-current interaction strength
with amplitudes above 2.3\% to 3.3\%, depending on frequency, and derived limits
on oscillating proton and neutron weak couplings,
$|\delta C_{1p}|\lesssim1.6\times10^{-2}$ and
$|\delta C_{1n}|\lesssim1.1\times10^{-2}$ at low frequencies. These limits do not
depend on the origin of the oscillation. If it is attributed to the mass of the
$Z$ boson, other methods are more sensitive. New light mediators that couple to
the electron axial and nucleon vector currents are a possible origin to which
those methods do not directly apply. We also derived frequency-dependent
constraints on the interactions of pseudoscalar and pseudovector fields with
atomic electrons. We also obtained a limit on the static electron coupling
$|b_0^e|\lesssim4.9\times10^{-13}$\,GeV, improving the
previous Yb limit by a factor of four.
The search for sidereal variations revealed a weak hint
at the second harmonic of the sidereal frequency, which
cannot be distinguished from a solar-day variation
with the present data. 
Future atomic PNC experiments with improved precision and longer acquisition times could extend these searches to weaker couplings and lower oscillation frequencies, complementing other laboratory probes of new physics.


\begin{acknowledgments}
    
We thank I. Papadakis for helpful discussions. This work was supported by the European Research Council (ERC) under the European Union Horizon 2020 research and innovation program (project YbFUN, grant agreement No 947696), and by the Australian Research Council Grant No.\ DP230101058. This work was also supported by the Cluster of Excellence ``Precision Physics, Fundamental Interactions, and Structure of Matter'' (PRISMA++ EXC 2118/2) funded by the German Research Foundation (DFG) within the German Excellence Strategy (Project ID 390831469), and by the Helmholtz Association through the project Quantum Sensing for Fundamental Physics (QS4Physics) from the Innovation Pool of the research field Helmholtz Matter.

\end{acknowledgments}

\subsection*{Data Availability}
The data and analysis code supporting the findings of this
study are available from the corresponding author upon
reasonable request.

\subsection*{AI Use Disclosure}

OpenAI ChatGPT was used to assist with the development and debugging of code employed in the numerical analysis. OpenAI ChatGPT and Anthropic Claude were also used in discussing possible models,
in making order-of-magnitude estimates, in searching the literature and in
drafting parts of the text. The authors reviewed this material and take full
responsibility for the content.

\appendix

\section{Nuclear corrections to the PNC amplitude}
\label{app:nuclear_corrections}

We derive the nuclear dependence of the
PNC amplitude in Eq.\,(\ref{eq:zeta_nuclear}),
following Refs.\,\cite{DereviankoPRA2002,
BrownPRC2009}.

The effective nuclear weak charge, including
finite nuclear-size effects, is
\begin{equation}
\overline{Q}_W(N)
=-0.989Nq_n+0.071Zq_p\,,
\label{eq:app_Qbar}
\end{equation}
where $q_n$ and $q_p$ are the neutron and proton
overlap factors with the electron wavefunction. The corresponding weak charge, without these factors, is \mbox{$Q_W(N)=-0.989N+0.071Z$}.

In the sharp-edge nuclear model,
\begin{equation}
q_n\simeq
1-\frac{3}{70}(\alpha Z)^2
\left[1+5\left(\frac{R_n}{R_p}\right)^2\right]\,.
\label{eq:app_qn}
\end{equation}
For identical neutron and proton distributions (i.e. $R_n=R_p$),
we have $q_n=q_p=q_0$, where
\begin{equation}
q_0=1-\frac{9}{35}(\alpha Z)^2\,.
\label{eq:app_q0}
\end{equation}

\noindent Defining the neutron skin 
$\Delta R_{np}=R_n-R_p$ and writing
$R_n/R_p=1+\epsilon$, with
$\epsilon=\Delta R_{np}/R_p$, we obtain
\begin{equation}
\begin{split}
q_n
&\simeq 1-\frac{3}{70}(\alpha Z)^2
[1+5(1+\epsilon)^2]\\
&\simeq q_0-\frac{3}{7}(\alpha Z)^2\epsilon
\equiv q_0+\delta q_n\,,
\end{split}
\label{eq:app_qn_expansion}
\end{equation}
where we kept the linear $\epsilon$ only.

Substituting $q_p=q_0$ and
$q_n=q_0+\delta q_n$ into
Eq.\,(\ref{eq:app_Qbar}) gives
\begin{equation}
\begin{split}
\overline{Q}_W(N)
&=-0.989N(q_0+\delta q_n)+0.071Zq_0\\
&=q_0Q_W(N)-0.989N\delta q_n\\
&=q_0Q_W(N)[1+\delta_{\mathrm{NS}}^{\mathrm{eff}}(N)]\,,
\end{split}
\label{eq:app_Qbar_factor}
\end{equation}
with
\begin{equation}
\delta_{\mathrm{NS}}^{\mathrm{eff}}(N)
=-\frac{0.989N}{q_0Q_W(N)}\delta q_n\,.
\label{eq:app_delta_exact}
\end{equation}

\noindent Since the neutron term dominates $Q_W(N)$,
we have $Q_W(N)\simeq-0.989N$.
Equation\,(\ref{eq:app_delta_exact}) can
therefore be rewritten as
\begin{equation}
\begin{split}
\delta_{\mathrm{NS}}^{\mathrm{eff}}(N)
&=-\frac{0.989N}{Q_W(N)}
  \frac{\delta q_n}{q_0}\\
&\simeq\frac{\delta q_n}{q_0}\,.
\end{split}
\label{eq:app_delta_q0}
\end{equation}

\noindent Substituting the expressions for $\delta q_n$
and $q_0$ from
Eqs.\,(\ref{eq:app_qn_expansion}) and
(\ref{eq:app_q0}), respectively, gives
\begin{equation}
\begin{split}
\delta_{\mathrm{NS}}^{\mathrm{eff}}(N)
&\simeq
-\frac{3}{7}
\frac{(\alpha Z)^2}
{1-\frac{9}{35}(\alpha Z)^2}
\frac{\Delta R_{np}(N)}{R_p(N)}\,.
\end{split}
\label{eq:app_delta_q0_explicit}
\end{equation}

\noindent Expanding $\delta_{\mathrm{NS}}^{\mathrm{eff}}(N)$
and retaining only the leading term of
order $(\alpha Z)^2$, we obtain
\begin{equation}
\begin{split}
\delta_{\mathrm{NS}}^{\mathrm{eff}}(N)
&\simeq-\frac{3}{7}(\alpha Z)^2
\frac{\Delta R_{np}(N)}{R_p(N)}\\
&\equiv\delta_{\mathrm{NS}}(N)\,.
\end{split}
\label{eq:app_delta_NS}
\end{equation}

\noindent With this, Eq.\,(\ref{eq:app_Qbar_factor}) becomes
\begin{equation}
\overline{Q}_W(N)\simeq
q_0Q_W(N)[1+\delta_{\mathrm{NS}}(N)]\,.
\label{eq:app_Qbar_result}
\end{equation}

The nuclear dependence of the PNC transition
amplitude can be obtained from the weak-interaction
matrix elements. Following
Refs.\,\cite{DereviankoPRA2002,BrownPRC2009,
ViatkinaPRC2019}, the  
nuclear-spin-independent weak matrix element between atomic states $|i\rangle$ and $|j\rangle$
can be written as
\begin{equation}
\langle j|H_W|i\rangle =
\frac{G_F}{2\sqrt{2}}\,
C_{ji}R_p^{2\gamma-2}\overline{Q}_W\,,
\label{eq:app_weak_matrix}
\end{equation}
where $G_F$ is the Fermi constant,
$\gamma=\sqrt{1-(\alpha Z)^2}$, and $C_{ji}$
is an electronic coefficient determined by
the atomic wavefunctions. 

The PNC E1 amplitude
$\zeta$ between two states $|i\rangle$ and
$|f\rangle$ of the same nominal parity
arises from the weak-interaction mixing
with intermediate states $|n\rangle$
of opposite parity. The amplitude is given by
\begin{equation}
\begin{split}
\zeta =
\sum_n \bigg[
&\frac{
\langle f|d|n\rangle
\langle n|H_W|i\rangle
}{E_i-E_n}\\
+&
\frac{
\langle f|H_W|n\rangle
\langle n|d|i\rangle
}{E_f-E_n}
\bigg]\,,
\end{split}
\label{eq:app_PNC_sum}
\end{equation}
where $d$ is the electric-dipole operator
and $E_i$, $E_f$, and $E_n$ are the
unperturbed atomic energies.

Substituting Eq.\,(\ref{eq:app_weak_matrix})
into Eq.\,(\ref{eq:app_PNC_sum}), we obtain
\begin{equation}
\begin{split}
\zeta(N)={}&
\frac{G_F}{2\sqrt{2}}\,
R_p(N)^{2\gamma-2}\overline{Q}_W(N)\\
&\times\sum_n\bigg[
\frac{\langle f|d|n\rangle C_{ni}}
{E_i-E_n}\\
&\hspace{21mm}+
\frac{C_{fn}\langle n|d|i\rangle}
{E_f-E_n}
\bigg]\,.
\end{split}
\label{eq:app_PNC_expanded}
\end{equation}

\noindent The quantity in the sum has negligible dependence on neutron number, being predominantly determined by electronic structure. Defining an electronic coefficient
\begin{equation}
\begin{split}
k_{\mathrm{el}}=
\frac{G_F}{2\sqrt{2}}
\sum_n\bigg[
&\frac{\langle f|d|n\rangle C_{ni}}
{E_i-E_n}\\
+&\frac{C_{fn}\langle n|d|i\rangle}
{E_f-E_n}
\bigg]\,,
\end{split}
\label{eq:app_kel}
\end{equation}

\noindent the Eq.\,(\ref{eq:app_PNC_expanded}) can be written as
\begin{equation}
\zeta(N)\simeq
k_{\mathrm{el}}R_p(N)^{2\gamma-2}
\overline{Q}_W(N)\,.
\label{eq:app_zeta_initial}
\end{equation}

\noindent Using the result derived above for $\overline{Q}_W(N)$ 
[Eq.\,(\ref{eq:app_Qbar_result})],
\begin{equation}
\overline{Q}_W(N)\simeq
q_0Q_W(N)[1+\delta_{\mathrm{NS}}(N)]\,,
\end{equation}
we find
\begin{equation}
\begin{split}
\zeta(N)\simeq{}&
k_{\mathrm{el}}q_0
R_p(N)^{2\gamma-2}Q_W(N)\\
&\times[1+\delta_{\mathrm{NS}}(N)]\,.
\end{split}
\label{eq:app_zeta_intermediate}
\end{equation}

Finally, introducing the charge radius
$R_{p,\mathrm{ref}}$ of a reference isotope,
we can rewrite $\zeta(N)$ as

\begin{equation}
\begin{split}
\zeta(N)\simeq{}&
k_{\mathrm{at}}Q_W(N)
\left[\frac{R_p(N)}{R_{p,\mathrm{ref}}}
\right]^{2\gamma-2}\\
&\times[1+\delta_{\mathrm{NS}}(N)]\,.
\end{split}
\label{eq:app_zeta_final}
\end{equation}

\noindent This is Eq.\,(\ref{eq:zeta_nuclear}) of the
main text, with the  constant
\begin{equation}
k_{\mathrm{at}}\equiv
k_{\mathrm{el}}q_0
R_{p,\mathrm{ref}}^{2\gamma-2}\,,
\label{eq:app_kat}
\end{equation}
which is isotope-independent.
\section{Signal-injection Monte Carlo implementation}
\label{app:injection_details}

The injection analysis used nested iterations over independent
MC  trials, injected frequencies, and injected amplitudes.
At the beginning of each trial, a new 861-point noise-only
dataset was generated from Eq.\,(\ref{eq:MC_null}), with the
same isotope-specific Gaussian noise widths $\sigma_{iso(i)}$ as in the primary
\textit{null} MC runs. The experimental timestamps, isotope labels,
and point-by-point error bars were retained.

For each noise realization, 500 injected frequencies were tested
on a uniformly spaced grid. The frequencies
ranged from $3.31\times10^{-8}$ to $2.64\times10^{-4}$\,Hz,
with a step of  $\approx5.29\times10^{-7}$\,Hz.
The range of injected frequencies is slightly extended relative to the
grid used to compute the experimental periodograms. This is to investigate the behavior of the $C_{95}(f)$ data at the edges of the spectrum.

At each injected frequency $f_{\mathrm{inj}}$, one phase
$\phi_{\mathrm{inj}}$ was drawn randomly from $[0,2\pi)$.
Nine values of $C_{\mathrm{inj}}$ were then tested using
this same noise realization and phase. A new phase was drawn
at the next injected frequency, while the underlying noise
realization was retained until the next MC trial.

A total of 300 independent MC  trials were carried out. The complete run followed a nested-loop procedure, producing
$300\times500\times9=1\,350\,000$ injected datasets,
and same number of periodogram scans. 

The obtained $C_{95}(f)$ spectrum showed increased
values at the edges of the injected-frequency
grid. This is not a concern for the high-frequency end of our studies, since  we performed the injections up to $2.64\cdot 10^{-4}$\,Hz, 
a few percent above the  $0.9f_{\mathrm{Nyq}}=2.5\cdot10^{-4}$
\,Hz of the actual experimental periodogram. However, at the low-frequency end, the first point was 
discarded. The reported
$C_{95}(f)$ spectrum thus covers
$5.62\times10^{-7}$ to $2.5\times10^{-4}$\,Hz.

Below we detail how the $C_{95}(f)$ spectrum was obtained
from the signal-injection simulations. First, the \textit{null} model
was fitted to the experimental data to determine
$a_{\mathrm{null}}$ and $b_{\mathrm{null}}$.
For each MC trial, a noise-only synthetic dataset was then
generated according to Eq.\,(\ref{eq:MC_null}).
Oscillatory signals of specified frequency and amplitude
were subsequently added to this dataset, as described by
Eq.\,(\ref{eq:MC_injection}).

For each injected dataset, the \textit{null} model was refitted to
obtain $\chi^2_{\mathrm{null}}$. The \textit{full} model was then
fitted across the entire trial-frequency grid, yielding
$\chi^2_{\mathrm{full}}(f)$ and the corresponding
$\Delta\chi^2(f)=\chi^2_{\mathrm{null}}-
\chi^2_{\mathrm{full}}(f)$.
The maximum value over the scanned frequencies,
$\Delta\chi^2_{\max,\mathrm{inj},X}$, was recorded.
The detection criterion was
\begin{equation}
\Delta\chi^2_{\max,\mathrm{inj},X}
\geq\Delta\chi^2_{\mathrm{th},X}\,,
\label{eq:detection_criterion}
\end{equation}
where the thresholds for the three templates are listed in
Table\,\ref{tab:template_results} and correspond to a
global false-alarm probability of 5\%.
An injection was counted as detected if its maximum
exceeded this threshold.

\begin{figure}[ht!]
    \centering
    \includegraphics[width=\columnwidth]{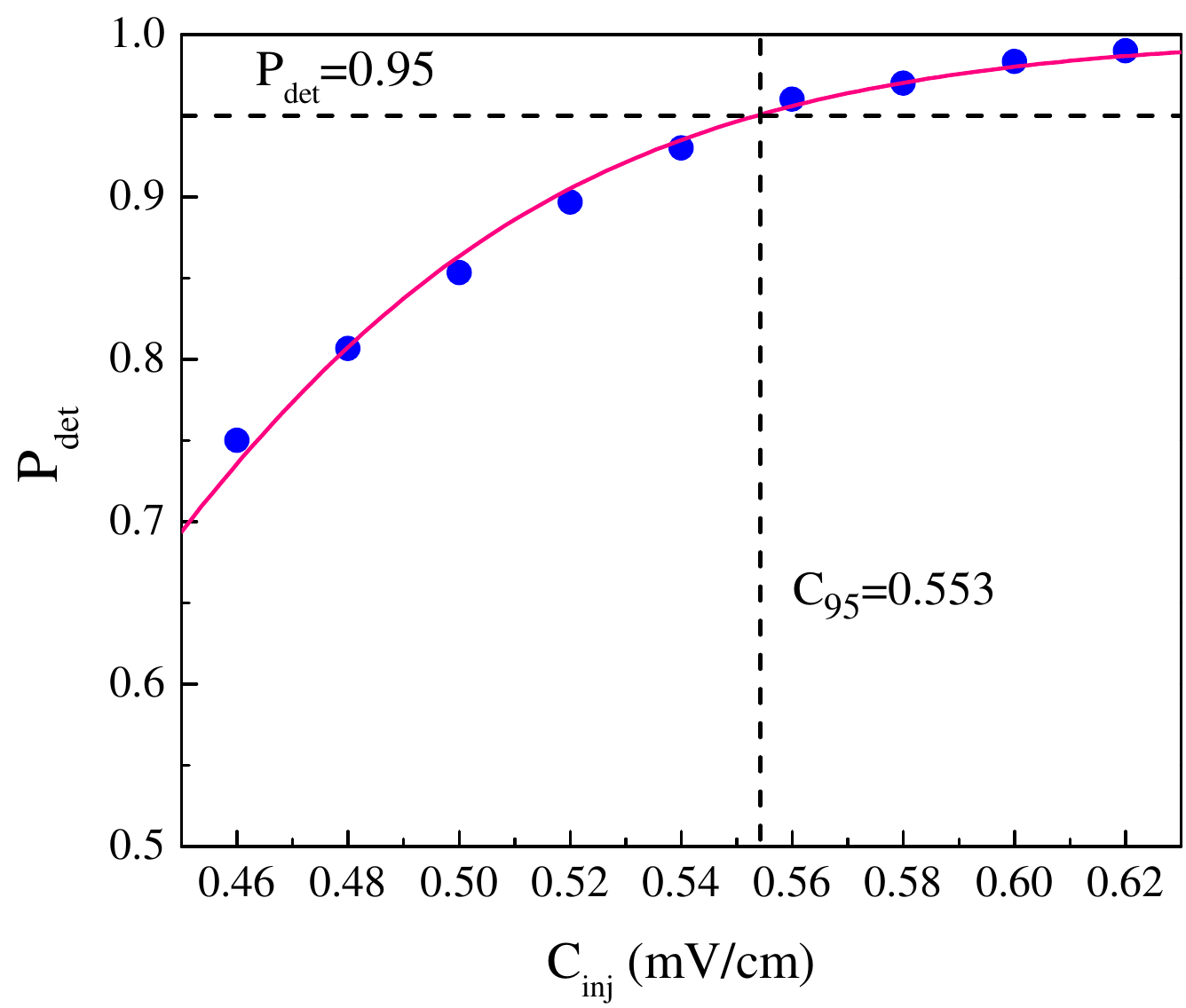}
    \caption{\small{Example of detection probability versus injected oscillation amplitude at $f\simeq1.219\times10^{-4}$\,Hz. Points show the fraction of injected datasets that exceed the global periodogram threshold; the curve is the fitted sigmoid. The intersection with $P_{\mathrm{det}}=0.95$ gives $C_{95}=0.553$\,mV/cm for this frequency.}}    \label{fig:C95fit}
\end{figure}

For each frequency and amplitude, the number of detections
was counted, yielding estimates of $P_{\mathrm{det}}$ using
Eq.\,(\ref{eq:Pdet}), with $N_{\mathrm{trials}}=300$.
The resulting detection probabilities
as functions of injected amplitude were fitted to a sigmoid,
\begin{equation}
P_{\mathrm{det}}(C)=
\frac{1}{1+\exp[-(C-C_{50})/s]}\,,
\label{eq:sigmoid}
\end{equation}
where $C_{50}$ and $s$ are fit parameters (A representative detection-probability curve and its fitted
sigmoid are shown in Fig.\,\ref{fig:C95fit}.) Solving for $C_{95}(f)$:
\begin{equation}
C_{95}(f)=C_{50}(f)+s(f)\ln 19\,.
\label{eq:C95}
\end{equation}

\noindent The inferred 95\% CL exclusion is shown in Fig.\,\ref{fig:Limits}.


\bibliographystyle{apsrev4-2}
\bibliography{bibliography}

\end{document}